\pdfoutput=1
\documentclass[11pt,a4paper]{article}
\usepackage[margin=2.5cm]{geometry}
\usepackage{amsmath,amssymb}
\usepackage{graphicx}
\usepackage{caption}
\usepackage{pdfpages}  
\usepackage{times}     
\usepackage{cite}       
\usepackage{authblk}   
\usepackage{graphicx}%
\usepackage{multirow}%
\usepackage{amsmath,amssymb,amsfonts}%
\usepackage{amsthm}%
\usepackage{mathrsfs}%
\usepackage{appendix}%
\usepackage{xcolor}%
\usepackage{textcomp}%
\usepackage{manyfoot}%
\usepackage{booktabs}%
\usepackage{algorithm}%
\usepackage{algorithmicx}%
\usepackage{algpseudocode}%
\usepackage{listings}%
\usepackage{mathtools}%
\usepackage{empheq,etoolbox}%
\usepackage{threeparttable} %
\usepackage{url}            %
\providecommand{\bibcommenthead}{}
\providecommand{\urlprefix}{URL }

\begin{document}
\title{\textbf{Evidence of picosecond crystallization in gold}}

\author[1,*]{Emiliano Principi}
\author[2]{Othmane Benhayoun}
\author[1]{Carlo Spezzani}
\author[1]{Mauro Trovo}
\author[1]{Gabor Kurdi}
\author[3]{Giorgio Cortelli}
\author[4,5]{Xavier F. D. Stragier}
\author[4]{Joel W. Reid}
\author[1]{Riccardo Mincigrucci}
\author[1]{Laura Foglia}
\author[1]{Filippo Bencivenga}
\author[1]{Michele Manfredda}
\author[5]{Harry van Doorn}
\author[2]{Bernd Bauerhenne}
\author[2,7]{Dmitry Ivanov}
\author[6,3]{Federico Boscherini}
\author[1]{Claudio Masciovecchio}
\author[5]{Jom Luiten}
\author[2]{Martin E. Garcia}
\author[1,8,*]{Luca Giannessi}

\affil[1]{\small Elettra - Sincrotrone Trieste S.C.p.A., Strada Statale 14 - km 163,5 in AREA Science Park, 34149 Basovizza, Trieste, Italy}
\affil[2]{\small Theoretical Physics and Center for Interdisciplinary Nanostructure Science and Technology (CINSaT), University of Kassel, Heinrich-Plett-Str. 40, 34132 Kassel, Germany}
\affil[3]{\small Department of Physics and Astronomy, Alma Mater Studiorum - Università di Bologna, Viale C. Berti Pichat 6/2, 40127 Bologna, Italy}
\affil[4]{\small Canadian Light Source Inc., 44 Innovation Boulevard, Saskatoon, SK S7N 2V3, Canada}
\affil[5]{\small Department of Applied Physics and Science Education, Eindhoven University of Technology, P.O. Box 513, 5600 MB Eindhoven, Netherlands}
\affil[6]{\small CNR-IMM, Sezione di Bologna, Via Gobetti 101, 40129 Bologna, Italy}
\affil[7]{\small ITMO University, Kronverksky Pr. 49, bldg. A, 197101 St. Petersburg, Russia}
\affil[8]{\small ENEA C.R. Frascati, Via E. Fermi 45, 00044 Frascati, Rome, Italy}

\affil[*]{\small Corresponding authors: \textit{emiliano.principi@elettra.eu}, \textit{luca.giannessi@elettra.eu}}

\date{}
\maketitle

\noindent\textbf{Atoms in condensed matter typically organize into crystalline structures under 
conditions of low or moderate temperature and pressure. This behavior arises from 
the delicate balance between ionic electrostatic forces and the interatomic bonding 
resulting from the spatial localization of valence electrons around nuclei. 
The stationary properties of crystals have been extensively studied and characterized 
for decades using x-ray, electron and neutron diffraction techniques 
\cite{Bra1913,ShuWol1948,Cow1995,KemAlc2017}. More recently, time-resolved methods have revolutionized 
our understanding of crystalline matter, extending experimental insights into the 
ultrafast dynamical properties of ordered atomic structures 
\cite{WilMou1984,SidCav1999,RouRis2001,SokBlo2003,SiwDwy2003,FriRei2007}. 
Experiments now demonstrate that atomic long-range order in metallic crystals can 
collapse within a few picoseconds following exposure to intense femtosecond laser 
pulses \cite{MoChe2018,HohWel2000,ErnHar2009}, leading to solid-to-liquid phase 
transitions. However, the reverse process --the picosecond crystallization of a molten 
metal-- has neither been observed nor reported so far. 
In turn, the ultrafast dynamics of crystal nucleation, a fundamental process in the formation 
of most solid matter in the universe \cite{KelGre2010}, remains an
intriguing phenomenon that is yet to be fully understood \cite{Lut2019,GoeGon2023,AueFre2001}. 
Here, we present the first real-time observation of the picosecond-scale arrangement 
of gold atoms into a face-centered cubic crystalline structure, initiated from the 
liquid phase. This achievement was made possible through a novel ultrafast electron 
diffraction scheme, combining a free-electron laser pump with an electron 
probe. 
Our large-scale molecular dynamics simulations reveal that the picosecond recovery of crystalline order 
occurs in the presence of an acoustic sub-THz mode, arising from the rapid relaxation of structural 
stresses following ultrafast excitation.
The adopted methodology represents a significant advancement in time-resolved 
studies of atomic long-range order restoration. For the first time, coherent atomic lattice 
motion, triggered by impulsive sample excitation, is exploited to tune the 
thermodynamic conditions of the sample on the picosecond time scale. 
This breakthrough opens new avenues for unconventional experimental approaches to 
track ultrafast phase transitions between high- and low-symmetry phases in 
condensed matter.}
\bigskip

The bonding energy of a metallic crystal is a few eV per atom, corresponding 
to energy densities on the order of MJ/kg. This high energy density is responsible 
for the extreme structural stability of solid matter at temperatures between zero 
and hundreds of degrees Kelvin. However, ultrashort laser pulses can locally deposit 
on a target material, within a few tens of femtoseconds, an optical energy equivalent 
to the bonding energy, thereby destabilizing the atomic crystalline structure and 
triggering picosecond melting \cite{Gam2011}. 
Conversely, the inverse process of extracting the same amount of energy 
from a liquid specimen within the femtosecond time scale poses significant 
challenges and currently remains beyond our capabilities.
This represents a critical obstacle to monitoring the formation of crystals on the 
picosecond time scale in a laboratory setting.
We have developed an experimental approach to circumvent
the limitations of ultrafast cooling and create the conditions necessary 
to capture the picosecond dynamics of a first-order phase transition from a liquid 
metal to a solid metallic crystal. This approach leverages the unprecedented 
combination of a free-electron laser (FEL) extreme ultraviolet (EUV) pulse with 
an ultrashort bunch of nonrelativistic electrons in a pump-probe fashion, enabling 
single shot ultrafast electron diffraction (UED) measurements.
This scheme has been applied to gold nanometric foils, where absorption of the intense EUV radiation launches a longitudinal acoustic mode. The resulting picosecond modulation of density and temperature periodically creates the conditions for ultrafast recrystallization, which is captured by UED.
Time resolved UED experiments are complemented by large-scale simulations 
of the picosecond structural dynamics of a gold cell containing 
approximately 12 million atoms.
These simulations not only reproduce the experimental results but also offer a comprehensive interpretation of the observed phenomena.

\section*{Experimental setup}

\begin{figure}[ht]
	\centering
	\includegraphics[width=90mm]{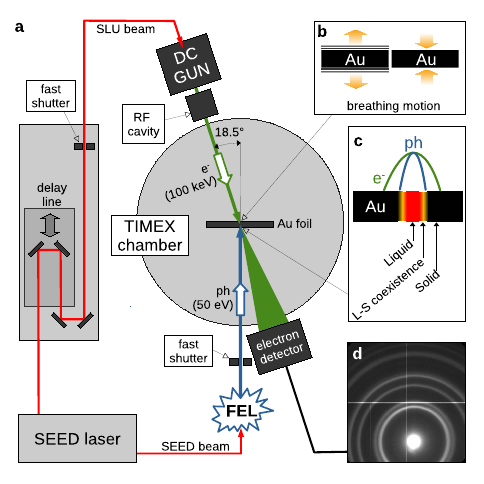}
	\caption{\textbf{Experimental setup for FEL/pump-UED/probe measurements.}
		\textbf{a}, The UED experiment uses a 100 keV electron gun, coupled with a radiofrequency (RF) cavity to compress electron bunches to a few hundreds of femtoseconds at the sample. A portion of the seed laser from the FERMI FEL source (SEED beam) excites the gun's photocathode (SLU beam). UED patterns are captured by a 4-quadrant electron detector, and single-shot pump-probe operation is achieved through two mechanical fast shutters.
		\textbf{b}, Schematic illustration of the FEL-induced breathing motion of the gold foil,
		\textbf{c}, 
		Sketch of the transverse intensity profiles of the FEL pump (blue) and electron probe (green) beams on the sample. Both distributions are Gaussian, with $\sigma_{\text{FEL}} = 34 \mu m$ and $\sigma_{\text{e}} = 77 \mu m$. The central portion of the FEL beam fully melts the sample, while the beam tails generate a solid-liquid coexistence region. Approximately 45$\pm$10\% of the electron bunch probes the fully melted region,  10$\pm$5\% the L-S coexistence region, and 45$\pm$10\% the solid region.  
		\textbf{d}, Representative electron diffraction pattern of the polycrystalline gold sample ($p$-Au) at ambient conditions obtained by integrating about 100 electron bunches
		(total charge $\approx$1 pC).}\label{fig_setup}
\end{figure}

The experiment was carried out at the TIMEX beamline (Fig. \ref{fig_setup}a) 
of the FERMI FEL in Trieste (Italy). 
The circularly polarized FEL pulse had a wavelength of 25 nm (about 50 eV of photon energy), 
a duration of 50 fs and a pulse intensity of about 35 $\mu$J. 
Tight focusing was achieved using an ellipsoidal mirror, with a $1.4 m$ focal length, operated 
at a grazing incidence angle of 2.5$^\circ$.
The resulting FEL spot on the sample exhibited a Gaussian transverse intensity profile 
with a width $\sigma_{\text{FEL}} \simeq 33 \mu m$.

Ultrafast electron diffraction measurements were performed using a sub-picosecond 
electron source developed by the University of Eindhoven 
\cite{OudJon2007} delivering 100 keV electron bunches with a charge of approximately 10 fC. 
Longitudinal compression by a radiofrequency cavity reduced the bunch duration at the sample to
 $500 \pm 200$ ~fs (FWHM) using a radiofrequency compression cavity \cite{OudJon2007}. 
Transverse focusing was achieved using two solenoids, resulting in an electron spot size of
$\sigma_{\text{e}} \simeq 77~\mu$m at the sample position.
The diffracted electrons were recorded downstream of the sample  
in transmission geometry using a four-quadrant electron detector 
at variable pump-probe delays following FEL excitation.

The samples consisted of a self-standing polycrystalline gold foil ($p$-Au, thickness $\simeq~20$ nm) 
and a monocrystalline gold slab ($c$-Au, [100]-oriented, thickness $\simeq~15$ nm) 
supported by a metallic mesh. 
Gold was selected for its large electron-scattering cross section and 
its simple face-centered cubic lattice structure.

The region exposed to the FEL absorbs an average energy density of several $MJ/kg$, leading to hydrodynamic expansion followed by material ejection on the nanosecond timescale. 
This destructive process occurs well after the picosecond dynamics of interest 
but ultimately produces holes with diameters comparable to the FEL beam FWHM. 
Consequently, measurements were performed in single-shot mode using a raster-scan approach.
Single-shot operation was achieved by reducing the native 50 Hz repetition rate of both pump and probe pulses through two fast mechanical shutters placed in the FEL and the \textit{seed laser for users} (SLU) paths (Fig. \ref{fig_setup}a). 
At each sample position, a pristine reference diffraction pattern was recorded prior to FEL excitation, 
followed by the pumped single-shot acquisition. 
The full acquisition cycle, including sample translation to a fresh position, required approximately 6 s. 
During the experiment, the sample was translated vertically with a spacing of several hundred micrometers 
between successive exposure sites, forming a serpentine pattern of holes across the foil.

\begin{figure}[ht]
	\centering
	\includegraphics[width=1.0\textwidth]{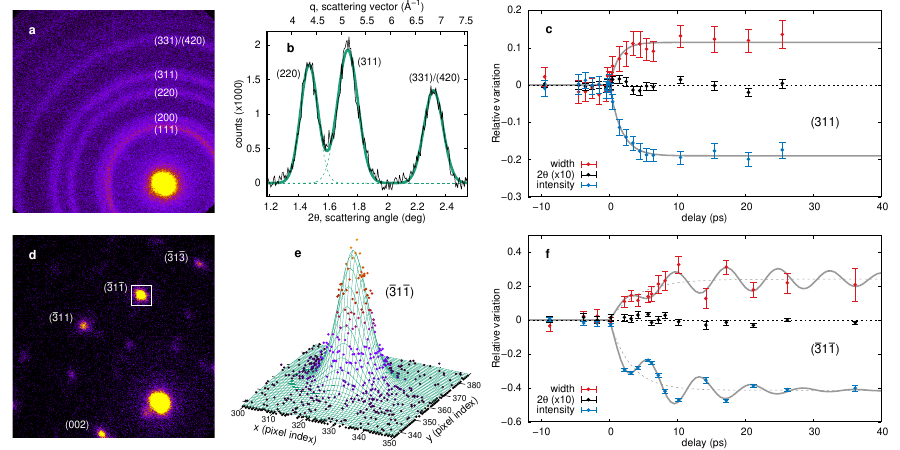}
	\caption{\textbf{Ultrafast electron diffraction measurements.} 
		\textbf{a-c}, $p$-Au; \textbf{d-f}, $c$-Au.
		\textbf{a}, Average of 43 single-shot electron diffraction patterns from the $p$-Au sample 
		under ambient conditions. 
		\textbf{b}, Portion of the radial profile (black line) of the pattern in panel ``a'' after 
		linear background removal. 
		The horizontal axis reports both the scattering angle $2\theta$  
		and scattering vector $q= 4\pi \sin \theta / \lambda$, where $\lambda$ is
		the electron wavelength.
		The green curve indicates the best Gaussian fit. 
		\textbf{c}, Relative variation of the main fit parameters of the (${311}$) peak as a 
		function of the delay between FEL pump and electron probe. Grey solid lines represent 
		exponential fits ($\tau_{\mathrm{w}}\simeq1.8$ ps, $\tau_{\mathrm{i}}\simeq2.0$ ps). 
		\textbf{d}, Average of 11 single-shot electron diffraction patterns from the $c$-Au sample 
		under ambient conditions. 
		\textbf{e}, Portion of the diffraction pattern around the (${\bar{3}1\bar{1}}$) peak, as indicated by 
		the white box in panel ``d''. The green curve represents the best Pseudo-Voigt fit. 
		The experimental data points are displayed only when their intensity exceeds 
		that of the Pseudo-Voigt curve.
		\textbf{f}, Relative variation of the fit parameters of the (${\bar{3}1\bar{1}}$) peak as a function of 
		the delay between FEL pump and electron probe. Grey curves represent multi-branch 
		sinusoidal fits (period: $T\simeq7.6$ ps, solid lines) over an exponential baseline 
		($\tau_{\mathrm{w}}\simeq4.1$ ps, $\tau_{\mathrm{i}}\simeq3.1$ ps, gray fine dashed lines).
	}\label{fig_expres}
\end{figure}

\section*{Methodology}

The high sensitivity of electron diffraction to long-range atomic order enables 
direct detection of crystallization in thin metallic foils.
At an electron energy of 100 keV, the inelastic mean free path in gold 
is approximately 17 nm \cite{SeaDen1979}, closely matching the sample thickness 
and allowing the probe electrons to sample the entire excited volume with optimal 
transmission and signal-to-noise ratio.
Importantly, the photocathode of the electron gun was driven by a fraction of the same 
femtosecond laser used to seed the FEL, referred to as SLU (Fig. \ref{fig_setup}a). 
This configuration limited the stochastic timing jitter between the FEL pump pulse and the 
electron probe to below 10 fs \cite{DanBen2014}.

Extreme-ultraviolet (EUV) photons couple efficiently to matter while minimizing multiphoton absorption 
and surface plasma formation \cite{LeeMoo2003}. As a result, EUV pumping is generally more effective 
than infrared or visible excitation for inducing femtosecond excitation in bulk metallic samples \cite{LeeMoo2003}. In the first few femtoseconds following EUV absorption, the energy deposition 
is dominated by impact ionization, Auger recombination, and deep interband transitions. 
The resulting nonequilibrium electron distribution relaxes toward a Fermi-Dirac distribution 
within less than one picosecond through rapid electron-electron scattering \cite{NdiWeb2022}.
Although the attenuation length of 50 eV photons in gold is approximately 10 nm \cite{HenGul1993}, 
homogeneous excitation across the full sample thickness is ensured by ballistic electrons. 
These electrons efficiently transport the absorbed energy from the front to the rear surface 
of the foil within a few tens of fs, i.e., before electron thermalization and the onset 
of lattice dynamics \cite{HohWel2000}.

\section*{FEL-driven structural dynamics in gold}
Longitudinal coherent lattice motion is a fs-laser driven structural 
dynamics observable in sub-micrometric slabs of solid materials \cite{ThoGra1986,DhaRog1994,MatLar2015}. 
These dynamics are often described as a sub-THz ``breathing'' motion associated 
with the formation of an acoustic standing wave throughout the thin slab, 
which induces periodic thickness fluctuations (Fig. \ref{fig_setup}b). 
The period $T$ of this breathing 
is proportional to the average thickness $d$ of the sample slab and inversely proportional to the speed 
of sound $v$ in the material: $T \simeq 2d/v$. 
Numerous time-resolved x-ray and electron diffraction experiments have validated this formula 
\cite{ParNie2005, NieWan2006,WanNie2008,NicShy2011,BugEsm2011,LiAsh2017,LiEls2019,WuTan2022}. 
For a gold crystal foil of average thickness 
$d=15$ nm, considering $v=3390$ m/s \cite{NicShy2011}, one obtains $T \simeq 8.8$ ps.
During the breathing dynamics, the thickness fluctuation is correlated with 
oscillations in the average pressure and temperature of the sample. 
Such changes are proportional to the amount of absorbed energy and 
can significantly alter the thermodynamic conditions of the sample 
on the picosecond timescale, potentially favoring phase transitions or coexistence. 

Previous UED experiments on single-crystalline gold have revealed the coexistence 
of liquid and solid phases after laser excitation up to an energy density regime 
of 0.18 $\text{MJ/kg}$ \cite{MoChe2018}.  
This metastable regime has been shown to persist for at least a few nanoseconds, 
i.e., significantly longer than the expected breathing-mode period of a nanometric gold foil. 
Under these conditions, the dynamic equilibrium between the solid and liquid fractions identified 
in \cite{MoChe2018} may be perturbed by the compression standing wave launched in the foil. 
Remarkably, our simulations indicate that within the solid-liquid coexistence 
regime observed in \cite{MoChe2018} the breathing mode periodically drives the system 
through thermodynamic conditions that transiently favor either the solid or the liquid phase, 
thereby modulating the solid fraction on the picosecond timescale, 
providing favorable conditions for the observation of ultrafast crystallization processes.

In our experiment, an energy density of about 0.18 MJ/kg is reached in the outer 
regions of the FEL pump spot, which are probed by a fraction of the electrons in the UED bunch 
(Fig. \ref{fig_setup}c). As a result, the measured diffraction pattern can be interpreted, 
to first order, as a linear combination of three contributions (Fig. \ref{fig_setup}c):
(i) scattering from the melted region at the centre of the FEL spot, 
where Bragg peaks vanish within a few picoseconds;
(ii) diffraction from the solid-liquid coexistence region at intermediate fluences, 
which exhibits persistent Bragg peaks with picosecond-scale dynamics driven by the breathing mode;
(iii) diffraction from the nearly unperturbed solid region at the edge of the beam, 
where Bragg peaks remain essentially unchanged.
Based on the combined analysis of experimental data and numerical simulations (see Supplementary Information), 
we estimate that 45$\pm$10\% of the electron probe interacts with the fully melted region, 
10$\pm$5\% with the solid-liquid coexistence region, and 45$\pm$10\%  with the fully solid fraction.

\section*{Picosecond crystallization revealed by electron diffraction}

In Fig. \ref{fig_expres}a,d, representative unpumped electron diffraction patterns 
are shown for the $p$-Au and $c$-Au samples, respectively. The analysis focuses on the ($311$) Bragg peak, 
which displays the clearest temporal evolution in both materials. 
The other Bragg reflections 
display similar dynamics, as reported in the Supplementary Information.
Figure \ref{fig_expres}b shows a Gaussian fit of the radially integrated diffraction profile 
of $p$-Au, obtained from the image in Fig. \ref{fig_expres}a after linear background subtraction, 
in the region including the ($220$), ($311$), and ($331$)/($420$) peaks. Figure \ref{fig_expres}e 
illustrates an example of a Pseudo-Voigt fit applied to the ($\bar{3}1\bar{1}$) Bragg peak in $c$-Au.
A Pseudo-Voigt line shape was also tested for the $p$-Au data, but did not yield a significant improvement 
in fit quality compared to a simple Gaussian. 
The relevant Bragg peak parameters monitored by the fit analysis are the intensity, width, and 
radial distance from the primary beam which is proportional to the scattering angle $2\theta$
for small $\theta$ angles. 
The temporal trend of the relative variation of fit parameters for both $p$-Au and $c$-Au 
samples, in a pump-probe delay range of about $40$~ps, is reported in Fig. 
\ref{fig_expres}c and \ref{fig_expres}f respectively. The error bars reflect the fit 
uncertainty on the parameters with an estimated confidence level of 1$\sigma$.

\begin{figure}[ht]
	\centering
	\includegraphics[width=1.0\textwidth]{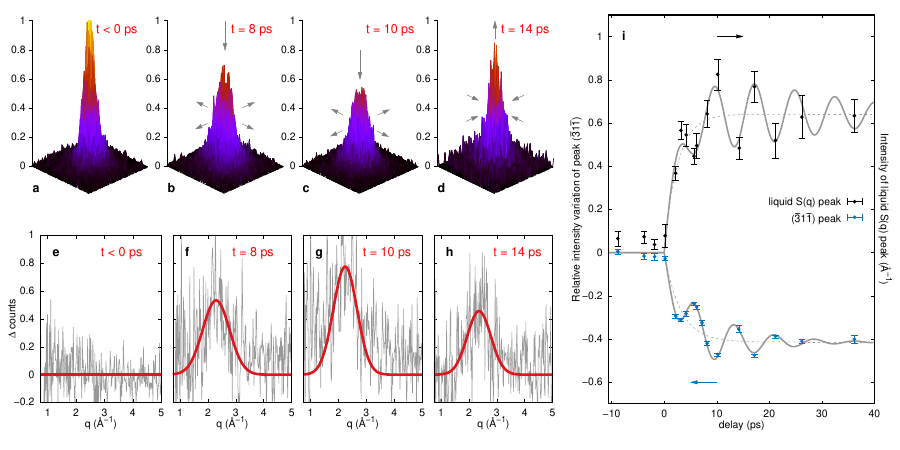}
	\caption{\textbf{Experimental evidence of periodic picosecond crystallization in gold.} 
		FEL-driven UED dynamics of the (${\bar{3}1\bar{1}}$) Bragg peak of $c$-Au and 
		the $S(q)$ peak of liquid Au as a function of the delay between the FEL pump and the electron probe. 
		The depicted profiles represent the average of 10--20 single-shot measurements. 
		\textbf{a}--\textbf{d}, (${\bar{3}1\bar{1}}$) Bragg peak profiles of FEL-pumped $c$-Au normalized 
		to the peak intensity under unexcited ambient conditions. The maximum attenuation and broadening of the (${\bar{3}1\bar{1}}$) Bragg peak are reached after 10~ps, followed by an ultrafast sharpening and increase 
		in intensity after 14~ps (Fig.~\ref{fig_expres}f). The peak dynamics are emphasized by the grey arrows. 
		\textbf{e}--\textbf{h}, $S(q)$ peak of liquid Au obtained as the difference between the pumped and unpumped 
		radially integrated UED profiles of $c$-Au after masking the Bragg peaks. 
		The red curves represent the best Gaussian fits.
		\textbf{a,e}, Ambient conditions; \textbf{b,f}, increase of the melted fraction; 
		\textbf{c,g}, maximum melted fraction; \textbf{d,h}, recrystallization. 
		\textbf{i}, Relative intensity variation of the (${\bar{3}1\bar{1}}$) Bragg peak, taken from Fig. \ref{fig_expres}f (left axis), compared with 
		the integrated intensity of the liquid gold $S(q)$ peak (right axis) as a function of the pump-probe delay. The solid grey curves represent sinusoidal fits (period: $T\simeq7.6$ ps) superimposed on an exponential baseline (fine dashed grey lines).
	}\label{fig_Braggpeak}
\end{figure}

The dynamics of the ($311$) peak  of the $p$-Au sample (Fig. \ref{fig_expres}c) is 
characterized by a clear exponential transient behavior. The intensity of the peak 
decreases with a time constant $\tau_{\mathrm{i}} = 2.0\pm0.2$ ps as a result of the rapid 
average temperature increase of the sample (Debye-Waller effect 
\cite{SiwDwy2003,MusMoo2010}), reaching an asymptotic variation of $-19\pm1\%$ of the initial intensity. 
Notably, the width of the peak exhibits an exponential 
 ($\tau_{\mathrm{w}} = 1.8\pm0.6$ ps) increase of $11\pm1\%$. 
Our theoretical simulations suggest that this effect can be attributed to the 
gradual size reduction of the nanometric solid grains in the Au polycrystalline 
sample, driven by the melting process. More details are provided in the next section.

The dynamics of the ($\bar{3}1\bar{1}$) peak of the $c$-Au sample (Fig. \ref{fig_expres}f) is more 
articulated. The baseline of the intensity and width variations remains exponential, 
as in the polycrystalline case, exhibiting larger asymptotic variations ($-41\pm1\%$ 
in intensity, $24\pm2\%$ in width) and larger time constants ($\tau_{\mathrm{i}} = 3.1\pm0.1$ ps, 
$\tau_{\mathrm{w}} = 4.2\pm1.0$ ps). However, a distinct oscillating behavior emerges 
across this exponential trend, which is apparently absent in the $p$-Au sample. 
Notably, both intensity and width change with the same period, exhibiting opposite phases. 
The sinusoidal fit of the data in Fig. \ref{fig_expres}f provides a period $T = 7.6\pm 0.1$ ps. 
This value is consistent with the expected FEL-induced breathing mode of a single 
crystal of gold with an average thickness of approximately 13 nm. 
Therefore, the fluctuations in the ($\bar{3}1\bar{1}$) Bragg peak parameters 
could be the manifestation of a cyclic alteration of the atomic long-range order in $c$-Au, 
driven by the breathing mode.

\begin{figure}[ht]
	\centering
	\includegraphics[width=1.0\textwidth]{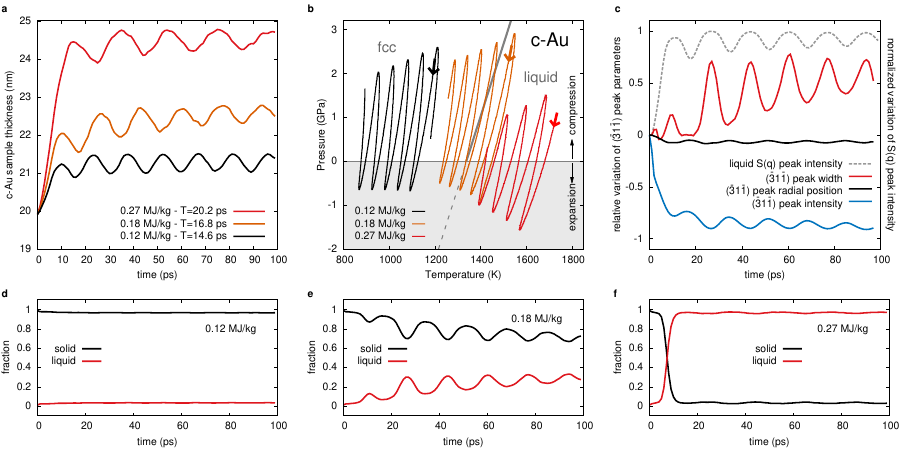}
	\caption{\textbf{Large-scale TTM-MD simulations.} 
		Theoretical calculations were performed on a $c$-Au slab 
		($100 \times 100 \times 20$ nm$^3$) under three different energy 
		density regimes: $0.12$, $0.18$, and $0.27$ MJ/kg, represented by black, 
		orange, and red curves, respectively.  
		\textbf{a}, Time evolution of the slab thickness. After an initial expansion, 
		the heated sample undergoes periodic cycles of expansion and contraction; the oscillation period $T$ is given in the legend.  
		\textbf{b}, Pressure-temperature phase diagram of $c$-Au. 
		The trajectories showing the thermodynamic state of the sample during the first $100$ ps 
		after excitation follow the same color code as in panel ``a''.
		Thick arrows indicate the direction of time evolution. 
		The interval between successive relative maxima 
		corresponds to the periods reported in panel ``a''.  
		The thick gray line marks the liquid-solid (\textit{fcc}) 
		coexistence boundary of gold \cite{You1975}, while the dashed line 
		is a linear extrapolation to negative pressures.  
		\textbf{c}, Simulated evolution of key parameters of the (${\bar{3}1\bar{1}}$) Bragg peak and intensity of the liquid gold structure factor $S(q)$ peak 
		for the $0.18$ MJ/kg case.  
		\textbf{d,e,f}, Time evolution of the solid (black curves) and liquid 
		(red curves) fractions in $c$-Au for the three excitation regimes.}
	\label{fig_simul}
\end{figure}

It is worth noting that the breathing-mode dynamics should also affect the scattering angle 
2$\theta$  through the periodic modulation of the average lattice spacing. However, 
in both $p$-Au and $c$-Au the relative variation of the scattering angle remains below 0.5\%, 
which is smaller than the sensitivity of our single-shot acquisition scheme. 
Consequently, no resolvable oscillatory behavior of	2$\theta$
can be detected under our experimental conditions (Fig. \ref{fig_expres}c,f). 
In contrast, the periodic variation of peaks intensity and width is exceptionally pronounced and 
can be appreciated by directly examining Fig. \ref{fig_Braggpeak}a-d, which 
displays the evolution of the normalized ($\bar{3}1\bar{1}$) Bragg peak 
as a function of pump–probe delay. The figure shows the attenuation of the Bragg peak 
intensity over the first 10 ps after excitation, consistent with the sample melting, 
accompanied by a tangible peak broadening. 
After 14 ps, the process is reversed, with a recovery of the peak intensity 
and a concurrent reduction of the peak width, compatible with an ultrafast increase 
of the crystalline fraction in the sample.

This scenario was further investigated by searching the UED patterns for the 
subtle diffuse scattering signal associated with the formation of a liquid 
fraction within the excited sample volume. For laser-excited gold, this signal 
is known to consist of a broad scattering halo within the scattering vector ($q$) range of 
2--3~\AA$^{-1}$ \cite{MoChe2018}, representing the primary peak of the 
structure factor $S(q)$ of the liquid phase. The $S(q)$ peak was isolated 
from the UED patterns of $c$-Au by performing a radial integration after 
masking the intense, coherent Bragg diffraction peaks (details are provided 
in the Supplementary Information). Fig.~\ref{fig_Braggpeak}e--h reports the 
difference between the radially integrated profiles of the pumped patterns 
and their respective unpumped references for selected pump--probe delays. 
At negative delays (Fig.~\ref{fig_Braggpeak}e), the difference profile 
remains flat within the experimental noise. In contrast, at positive delays 
(Fig.~\ref{fig_Braggpeak}f--h)
corresponding to those reported in Fig.~\ref{fig_Braggpeak}b--d, a clear peak 
emerges above the noise level. This feature, fitted with a Gaussian profile, 
is compatible with the primary peak of the $S(q)$ structure factor of liquid gold \cite{MoChe2018}. 
Crucially, as shown in Fig.~\ref{fig_Braggpeak}i, the integrated intensity of this liquid-phase $S(q)$ 
peak oscillates at the same frequency as that of the ($\bar{3}1\bar{1}$)
Bragg peak ($T \simeq 7.6$ ps), but in anti-phase.
This evidence confirms that the recovery dynamics exhibited by the ($\bar{3}1\bar{1}$) Bragg peak
in Fig.~\ref{fig_Braggpeak}a--d is directly correlated with the synchronous 
depletion of the liquid fraction (Fig.~\ref{fig_Braggpeak}e--h), providing experimental proof 
of the picosecond crystallization of gold.

\begin{figure}[ht]
	\centering
	\includegraphics[width=1.0\textwidth]{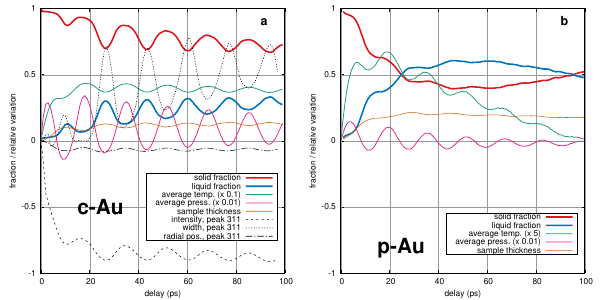}
	\caption{\textbf{Time dependence of relevant physical quantities.} 
		\textbf{a}, Calculated physical quantities for $c$-Au excited to an energy 
		density of $0.18$ MJ/kg (Fig. \ref{fig_simul}) are shown as a function of 
		time after excitation. All quantities oscillate with the same period, 
		governed by the sample's breathing mode. Some quantities are in phase with 
		the average temperature and pressure of the sample, while others are out of 
		phase. \textbf{b}, Calculated physical quantities for $p$-Au excited to an 
		energy density of $0.18$ MJ/kg. The amplitude of fluctuations is significantly 
		lower compared to the $c$-Au case.
	}\label{fig_comparison}
\end{figure}

\section*{Theory and simulations}
Large-scale molecular dynamics simulations, based on the two-temperature-model (TTM-MD), have been carried out on a $c$-Au cell of dimensions $100 \times 100 \times 20 \, \text{nm}^3$ (with [100]-orientation) and a $p$-Au cell of dimensions $20 \times 20 \times 20 \, \text{nm}^3$ 
to provide a robust interpretation of the experimental findings. 
These simulations resolve, with atomic precision, the coupled evolution of thickness, pressure, temperature, and local crystalline order, thereby offering a powerful framework to elucidate how the FEL-induced breathing mode dynamically couples to the thermodynamic state of the gold foil.
Fig. \ref{fig_simul}a shows the 
thickness expansion dynamics of the simulated $c$-Au crystal for three different energy 
densities close to the regime of liquid and solid gold coexistence \cite{MoChe2018}. 
The breathing motion is clearly observable, with a calculated period in reasonable agreement 
with the empirical formula $T=2d/v$, considering that the increment of the average temperature 
determines both the decreases of $v$ and the increase of $d$ (details in the Supplementary Information). 
The simulations also confirm that during the breathing dynamics, the thickness fluctuation 
is correlated with pronounced oscillations 
in the average pressure and temperature of the sample (Fig. \ref{fig_simul}b and \ref{fig_comparison}a). 
For the energy densities under considerations, the maximum variation of these quantities exceeds 
2 GPa for pressure and 100 K for temperature.
 
Moreover, looking at the 
simulations in Fig. \ref{fig_simul}a,b, it is worth noticing that the breathing mode 
is always present in the $c$-Au crystal whatever the energy density. 
However, there is a peculiar energy 
density region for $c$-Au, almost centered around $0.18$ MJ/kg, for which the breathing 
mode induces the gold sample oscillating across the coexistence line of the liquid and 
solid  \textit{fcc} phases in the gold phase diagram (Fig. \ref{fig_simul}b).
The consequence of this specific condition is illustrated in Fig. \ref{fig_simul}d-f, 
which shows how the solid (single-crystal) and liquid fractions of gold evolve in time 
as a function of the absorbed energy density. At low energy densities ($0.12$ MJ/kg), 
the gold system remains confined within the phase diagram region of solid phase stability, 
making the melting process unfavorable and leaving the solid fraction substantially 
unperturbed (Fig. \ref{fig_simul}d). Conversely, at higher energy densities ($0.27$ MJ/kg), 
the system lies in the region of stability of the liquid phase and almost entirely undergoes 
an ultrafast melting transition within 10 ps (Fig. \ref{fig_simul}f). In the intermediate 
regime of $0.18$ MJ/kg, the gold sample exhibits a slow gradual transition from the solid to 
the liquid phase, characterized by pronounced periodic fluctuations of the solid-liquid 
fraction driven by the breathing dynamics (Fig. \ref{fig_simul}e). Under these conditions, 
categorized as an ``incomplete melting'' regime in \cite{MoChe2018},
both ultrafast melting and crystallization occur simultaneously over the sample volume, 
with a rate dictated by the pressure and temperature conditions, providing the rare opportunity 
to experimentally detect both processes. 
From our calculations (Fig. \ref{fig_comparison}a), we find that crystallization rate exceeds the melting rate, leading to an increase in the solid fraction, when both the average pressure and temperature approach their maxima. This is consistent with previous calculations on laser-excited Ni and Au films \cite{IvaZhi2003}, which show that when lattice breathing is treated as an isentropic process, pressurization stabilizes the fcc crystal against the liquid phase, whereas lattice expansion favors melting.

Fig. \ref{fig_simul}c shows the predicted trend of width, intensity, and radial 
position of the ($\bar{3}1\bar{1}$) Bragg peak of a thin slab $100 \times 100 \times 20 \, \text{nm}^3$ 
of $c$-Au, for the energy density level of $0.18$ MJ/kg. The qualitative agreement between the 
experimental electron diffraction data in Fig. \ref{fig_expres}f and the theoretical 
results in Fig. \ref{fig_simul}c is remarkable. The amplitude of the variations is 
less pronounced in the experiment as the electron bunch probes both extremely 
excited and unexcited regions of the sample, yielding an averaged diffraction 
pattern. The calculated period of the oscillations is longer than in the experimental 
case because the simulated $c$-Au slab was thicker than the $c$-Au sample foil used 
in UED experiments. Further reducing the thickness of the simulated cell was 
found to dramatically increase the noise of the Bragg peaks' signal, rendering the data unusable. 
Fig.~\ref{fig_simul}c also illustrates the calculated intensity dynamics of the 
liquid gold $S(q)$ peak, which exhibits the same oscillation period as 
the ($\bar{3}1\bar{1}$) Bragg peak intensity but in perfect anti-phase, 
in full agreement with the experimental observations (Fig. \ref{fig_Braggpeak}i). 

The comparison of the evolution of calculated parameters (Fig. \ref{fig_comparison}a) 
demonstrates that the picosecond fluctuations of the ($\bar{3}1\bar{1}$) peak parameters in $c$-Au are 
correlated with the acoustic standing wave present in the sample, the solid fraction, 
and the average temperature and pressure fluctuations.
Simulations (details in the Supplementary Information) also show that suppressing the acoustic mode 
eliminates the modulation of the solid fraction, sample thickness and temperature. 
Therefore, molecular dynamics of $c$-Au confirms that the breathing motion plays a key role in the ultrafast modulation of both the Bragg peak parameters and the liquid gold $S(q)$ peak intensity observed by UED, and that the resulting dynamics are consistent with a periodic, picosecond-scale melting followed by the successive recrystallization.

Numerical simulations of the $p$-Au sample reveal that the heteregenous melting 
of the sample leads to considerable decrease of the size of the individual grains, 
which yields Bragg peak dynamics that are too noisy to be usable for analysis.
The analysis of other relevant quantities shown in Fig. \ref{fig_comparison}b 
indicates that the variations in pressure and temperature within the gold polycrystal 
are less pronounced compared to the monocrystalline case. 
Additionally, the liquid and solid fractions evolve smoothly over time, 
without displaying the oscillatory behavior observed in the $c$-Au sample. 
This aligns with the UED measurements reported in Fig. \ref{fig_Braggpeak}c 
and leads us to conclude that $p$-Au undergoes gradual melting without significant 
cyclic recrystallization.

\begin{figure}[ht]
	\centering
	\includegraphics[width=1.0\textwidth]{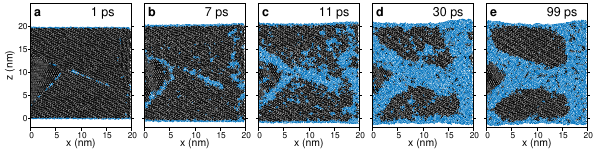}	
	\caption{\textbf{Polycrystalline Au atomic structure evolution.} 
		Simulation of the atomic structure of $p$-Au after ultrafast excitation 
		(energy density about $0.18$ MJ/kg). A sub-cell of 
		$20 \times 1 \times 20 \text{ nm}^3$, extracted from the entire simulated volume, 
		is depicted in the figure for selected time delays after excitation.   
		Points represent individual atoms, categorized by their Central Symmetry Parameter (CSP). 
		Atoms are displayed in different colors to indicate their phase: solid phase (CSP$\leq0.11$, black points), liquid phase (CSP$>0.11$, blue points). 
		The sample surfaces correspond to atoms at $z \simeq 0$ nm and $z \simeq 20$ nm 
		at a delay of 1 ps. 
		\textbf{a}, Just after excitation, melting starts at the surfaces and at the grains boundaries (heterogeneous melting).
		\textbf{b}, Heterogeneous melting gradually proceeds.
		\textbf{c,d}, Heterogeneous melting involves about half of the simulated volume. The average thickness of the 
		simulated cell increases
		\textbf{e}, Sample reaches a sort of stationary equilibrium exhibiting solid crystalline grains, 
		with a reduced volume, surrounded by vast regions of liquid gold. 
	}\label{fig_pAu-cell}
\end{figure}

\section*{Microscopic analysis of ultrafast structural changes}
Large-scale TTM-MD simulations can also provide an atomistic insight of the 
processes involved in the picosecond structural dynamics of gold, thus enriching 
the analysis of the experiment with other details. The simulated 
evolution of the atomic structure of $p$-Au under energy density of $0.18$ MJ/kg 
is illustrated in Fig. \ref{fig_pAu-cell}. It is evident that 
the melting process takes place and irreversibly evolves both at the surfaces 
and boundaries of the crystalline nanometric grains. The result of this 
dynamics is that the average size of the solid nanometric 
grains of $p$-Au gradually decreases, leading to the broadening of the Bragg peaks (Fig. \ref{fig_expres}c)
as predicted by the Scherrer equation \cite{HolGib2011}. Periodic adjustment of 
the lattice parameters of the residual solid phase is probably also present, 
however, its effect on the peak radial position ($2\theta$) appears negligible 
compared to the significant variation of both peak intensity and width, as observed 
experimentally in Fig. \ref{fig_expres}c. After tens of picoseconds, the sample 
appears composed of a certain number of solid grains surrounded by liquid gold. 
This locally alters both the thickness and average density of the sample slab.

\begin{figure}[ht]
	\centering
	\includegraphics[width=1.0\textwidth]{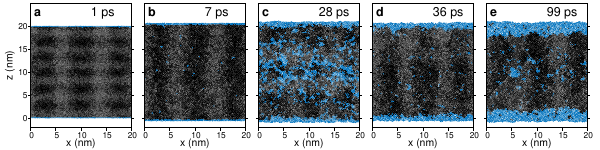}
	\caption{\textbf{Monocrystalline Au atomic structure evolution.} 
		Simulation of the atomic structure of $c$-Au after ultrafast excitation 
		(energy density about $0.18$ MJ/kg). A sub-cell of 
		$20 \times 1 \times 20 \text{ nm}^3$, extracted from the entire simulated volume, 
		is depicted in the figure for selected time delays after excitation.   
		Points represent individual atoms, categorized by their Central Symmetry Parameter (CSP). 
		Atoms are displayed in different colors to indicate their phase: solid phase (CSP$\leq0.11$, black points), liquid phase (CSP$>0.11$, blue points). 
		The sample surfaces correspond to atoms at $z \simeq 0$ nm and $z \simeq 20$ nm 
		at a delay of 1 ps. 
		\textbf{a}, Just after excitation, melting starts only at the surfaces (heterogeneous melting).
		\textbf{b}, Heterogeneous melting gradually proceeds at the surfaces, however traces of melted gold appear
		and rapidly disappear in the bulk of the sample (homogeneous melting).
		\textbf{c}, The process initiated in panel ``b'' proceeds. Stochastic formation of melted gold nuclei
		is evident in the bulk of the sample.
		\textbf{d}, While cumulative heterogeneous melting continues at the surfaces, the homogeneous melting 
		in the bulk is suppressed. Liquid nuclei of gold undergo ultrafast recrystallization favored
		by a change of the thermodynamic conditions upon sample compression.
		\textbf{e}, Cumulative heterogeneous melting continues at the surfaces. Homogeneous melting appears again 
		in the bulk, although the number of liquid nuclei is smaller. On a longer time scale only heterogeneous melting is present leading to a thinner solid slab of gold with melted surfaces. 
	}\label{fig_cAu-cell}
\end{figure}

Similar simulations carried out for $c$-Au for $0.18$ MJ/kg (Fig. \ref{fig_cAu-cell}) 
indicate that the $c$-Au ultrafast melting process is radically different from $p$-Au. 
In this case, surface-driven heterogeneous melting is accompanied by the stochastic nucleation 
of liquid gold domains throughout the bulk, revealing a homogeneous melting contribution 
that is substantially enhanced relative to the heterogeneous one, 
particularly when compared with the $p$-Au simulations.
While the heterogeneous melting mechanism proceeds gradually in a cumulative fashion, 
the liquid nuclei survive a few picoseconds and rapidly crystallize on the 
picosecond time scale. For example, at 28 ps after pump excitation 
(Fig. \ref{fig_cAu-cell}c) numerous liquid nuclei can be observed within 
the inner region of the sample. By 36 ps, those liquid nuclei are no longer
present, indicative of an ultrafast restoration of the crystalline long-range order.
The number of liquid nuclei present in the sample at a 
certain time delay depends on the thermodynamic conditions dictated by the 
sample breathing mode.

\section*{Conclusions and outlook}
We have demonstrated through an unprecedented experimental approach, 
corroborated by large-scale simulations, that liquid 
nuclei embedded in a nanometric slab of $c$-Au can organize themselves 
to form an  \textit{fcc} crystalline structure on a picosecond time scale. This 
achievement has been accomplished using the unconventional combination of 
a FEL EUV pump with a UED probe. Within this scheme, both the pump and probe 
penetration depth matches the nanometric sample thickness, required for 
generating volumetric isochoric heating and sub-THz lattice breathing. 
We have shown that the breathing motion plays an active role in our approach, 
as it drives the phase transitions. The breathing period in the $c$-Au sample is measured 
as 7.6 ps, indicating that first order phase transitions in the $c$-Au sample 
could occur in just 3.8 ps. 
The rise in the electron diffraction peak between the 10 and 14~ps delays, 
concomitant with the attenuation of the liquid $S(q)$ peak as shown in Fig. \ref{fig_Braggpeak}, 
represents the experimental evidence for picosecond crystallization in gold.

It is important to note that the time resolution for monitoring ultrafast 
phase transitions can be further improved by reducing the sample 
thickness, which would increase the breathing frequency. To achieve this, 
it may be necessary to optimize both the kinetic energy of the electron 
bunches and the energy of the EUV photons to maintain a good signal-to-noise 
ratio in UED patterns and ensure adequate pump penetration into the sample.  
We remark that the FEL EUV pump is crucial to the experiment, as it ensures 
isochoric volumetric heating of the gold specimens across the full range of 
explored energy densities. This minimizes undesirable temperature 
and pressure longitudinal gradients, as well as multi-photon absorption nonlinear effects 
at the sample surface. 

Notably, we have observed that periodic ultrafast crystallization does not occur in polycrystalline gold. 
In such samples, grain boundaries introduce multiple interrelated effects, such as acoustic mode damping, loss of spatial coherence, and heterogeneous melting, that collectively suppress macroscopic breathing oscillations. Hence, employing monocrystalline gold samples, which sustain coherent acoustic modes throughout the probed volume, is an essential prerequisite for achieving the picosecond recrystallization described in this study.

In perspective, the presented research opens new avenues for investigating 
the out-of-equilibrium phase coexistence dynamics in crystalline materials 
using single-shot pump-probe techniques applied to self-standing, containerless samples. 
This approach enables the mapping of extensive regions within the phase diagram of crystals, 
including areas where different phases coexist. Consequently, 
it becomes feasible to explore the dynamics of transitions between 
various phases. Covalent crystals, which exhibit low-density solid allotropes 
under ambient conditions, are particularly well-suited for these measurements. 
Indeed, in these materials, the simultaneous reduction of both temperature 
and pressure driven by the breathing motion are expected to strongly promote crystallization. 
These advancements highlight the potential of employing unconventional 
time-resolved techniques to delve into the ultrafast dynamics of 
phase transitions in condensed matter, encouraging further exploration of this 
experimental approach in combination with large-scale simulations.

\clearpage

\begin{appendices}
	
\section*{Materials and methods}\label{secA1}

\subsection*{Electron gun}
The electron bunches are generated by femtosecond photoemission from a copper cathode 
and subsequently accelerated to an energy of 100~keV in a static electric field 
\cite{OudJon2007, OudPas2010, PasVug2016, DrXWorks}. The UV fs-laser pulses used for 
electron extraction have a central wavelength of 265~nm ($\hbar \omega = 4.65 {\,\rm eV}$) 
and a duration of approximately 130~fs. These pulses, obtained as the third harmonic of 
795~nm laser pulses from an amplified Ti:Sapphire laser system (SLU), are focused onto 
the cathode with an rms spot size of $\sigma_{\rm r} = 30 {\,\rm \mu m}$
with an incidence angle of approximately $3^\circ$.
This configuration produces high-brightness electron bunches with an rms transverse 
normalized emittance of $\epsilon_n \approx 40 {\,\rm nm\cdot mrad}$ \cite{PasVug2016}.

The photocathode, positioned at $z=0 \,\rm mm$, is made of high-purity (99.99\%) oxygen-free copper, 
machined by single-diamond turning. Its photoemission quantum efficiency at 265~nm is typically 
$\geq 1 {\,\rm pC/\mu J}$. The cathode-anode assembly is cylindrically symmetric. The 
cathode has a flat circular emission area with a radius of 0.5~mm, while the anode 
features a circular hole with a radius of 8.0~mm. The center of the grounded anode is 
positioned 11.4~mm away from the cathode surface. A voltage of 100~kV applied between 
the anode and cathode creates an electric field $F_{\rm cath} = 12 {\,\rm MV/m}$ at 
the cathode center, enabling the extraction of high space-charge-density electron bunches. 
The electron bunches then exit the gun along the symmetry axis ($z$) through an hole
on the anode.

To obtain a complete diffraction pattern in a single shot, electron bunch charges of 
approximately $Q = 10 {\,\rm fC}$ were used \cite{OudJon2007, OudPas2010}. The bunch 
charge was measured by directing the electron beam onto the inner conductor of an SMA 
coaxial cable, with the protective outer sheath removed for grounding. The SMA cable
is positioned in the vicinity of the experimental samples. A Keithley 
picoammeter connected to the SMA cable monitored the average current induced by the 
electron beam. The desired bunch charge was adjusted by tuning the intensity of the 
SLU fs-laser.

\subsection*{Electron beam transport}

The initial high charge density associated with $Q=10 {\,\rm fC}$ gives rise to 
Coulomb self-forces $F_{\rm self} \approx Q/(2\pi\epsilon_0 \sigma_{\rm r}^2) 
\approx 0.15\,\rm MV/m$. As a result, the extracted bunches undergo rapid Coulomb 
expansion. Further increasing the bunch charge intensifies undesired effects such 
as the broadening of the electron packet duration and an increase in emittance, 
which affect the longitudinal and transverse size of the electron beam on the 
sample, respectively.

The bunch expansion is countered in the transverse direction by a set of three 
solenoidal magnetic lenses. The first solenoid, placed at the exit of the electron 
gun, collimates the electron beam. This solenoid has a rectangular cross section 
with 351 windings, a length of 61~mm, an inner radius of 43.5~mm, and an outer 
radius of 68~mm. The center of the coil is positioned at $z=60 \,\rm mm$. 
A couple of additional solenoids focus the electron bunch on the sample surface. The second 
solenoid has a rectangular cross section with 635 windings, a length of 40~mm, an 
inner radius of 20~mm, and an outer radius of 35~mm. Its center is at 
$z=318 \,\rm mm$. The third solenoid, with 650 windings, a length of 62~mm, an 
inner radius of 17.5~mm, and an outer radius of 38~mm, is centered at 
$z=588 \,\rm mm$. During the experiments the magnetic lenses were operated to 
transversally focus the electron bunch  
over a sample region with a diameter of about 170 $\mu$m (FWHM).

In the longitudinal direction, the bunch expansion is reversed by a single-cell 
resonant RF cavity, oscillating in TM$_{010}$ mode at a frequency 
$\omega/2\pi =2.998 \,\rm GHz$ \cite{OudJon2007, OudPas2010, Pasvan2013, DrXWorks}. 
The oscillating on-axis electric field is expressed as 
${\bf F}_{\rm cav}=F_0(z)\cos(\omega t + \phi_0) {\,\hat z}$, with $\phi_0$ as the 
RF phase at $t=0$. The cavity center is located at $z=z_{\rm cav}=488 {\,\rm mm}$ 
between the second and third solenoids. The effective cavity length is given by 
$L_{\rm cav} \equiv \int_{-\infty}^{\infty}F_0(z)/F_0(z_{\rm cav})\cos[\omega (z/v)] 
\,dz = 6{\,\rm mm}$, where $v=0.55 c$ is the longitudinal electron velocity. 
To achieve maximum bunch compression on the sample, the on-axis electric field 
strength should be $F_0(z_{\rm cav}) \approx 1.5{\,\rm MV/m}$, requiring 
approximately 23~W of RF power. The RF phase is set to 
$\phi_0 = \pi/2 -\omega\,z_{\rm cav}/v $, ensuring that electrons at the bunch 
front are decelerated while those at the back are accelerated, resulting in 
ballistic compression while maintaining the same average velocity. For proper 
compression, the bunch should experience the correct RF phase, which implies that 
the UV laser pulse should be synchronized with the RF field. If the RF phase is 
slightly misaligned, the bunch can still be compressed but experiences 
a small acceleration or deceleration, changing its arrival time at the sample.
Moreover, although the RF cavity acts as a positive temporal lens, it also functions 
as a negative transverse lens, causing radial defocusing of the electron bunch \cite{Pasvan2013}. 
Therefore, the RF cavity field and phase must be precisely adjusted in coordination with 
the magnetic lens fields to achieve an optimal balance between time compression, 
beam size at the sample, and the spatial resolution of the diffraction pattern. 

The transverse superposition of the FEL and electron beams is achieved by 
monitoring both beams on a YAG screen positioned on the sample plane. The 
FEL/electrons cross-correlation (longitudinal superposition) is determined by 
observing the shape and intensity of the primary electron beam on the 2D electron 
detector \cite{RaaFra2023} during a time scan of the photocathode fs-laser delay line. The 
measurement is performed with both beams delivered onto a TEM metallic grid positioned on the 
sample plane. The FEL-driven transient formation of localized plasma, 
tangibly alter the primary electron beam profile. 
This method allows determining the pump-probe overlap with picosecond accuracy.
The measurements were conducted by raster-scanning the samples, recording 
a single-shot UED pattern of the pristine sample at each scan position 
prior to probing the pumped sample.

The bunch longitudinal ($\sigma_t$) and transverse 
($\sigma_r$) sizes are calculated using the General Particle Tracer code GPT 
\cite{GPT}, with realistic field maps of the charged particle optics and 
consideration of Coulomb interactions between electrons.
Given the limited setup time, it was not possible to use an RF streak cavity to 
measure the electron bunch duration at the sample position. A theoretical 
estimation of the electron bunch length at the sample, based on GPT simulations,
corroborated by the assessment of the measured experimental dynamics,  
provides the value of  $500 \pm 200$ ~fs (FWHM).

\subsection*{Temporal Resolution}  
The best temporal resolution achievable in our experiment depends on the pulse duration  
of both the pump and probe beams, as well as on their relative arrival time jitter and drift,  
evaluated over the typical acquisition time for a time-delay scan (a few minutes).  
As mentioned earlier, the SLU fs-laser that illuminates the photocathode and generates  
the photoelectron bunch is a split off fraction of the same laser that, after processing,  
acts as the seeding laser and triggers FEL emission. Consequently, the FEL pulses  
and the photoelectron emission are naturally synchronized.  
The FEL pulse and the SLU propagate along two parallel paths and are recombined  
inside the experimental setup. Pump-probe experiments are performed by scanning  
the adjustable path length of the SLU. The residual jitter between the FEL and SLU pulses  
has been measured to be less than 10 fs over the few-minute timescale typical of a delay scan measurement~\cite{CinCle2014}.  
A slow drift of up to 200 fs can be observed over a timescale of several hours.  
The RF pilot used to drive the RF amplifier typically exhibits a phase noise  
of approximately 10 fs rms. Since it is not stabilized against environmental temperature variations, it can drift by a few hundred femtoseconds over the course of a day.  
GPT simulations indicate that the velocity bunching cavity amplifies  
the arrival jitter of the electron bunch at the sample by approximately a factor of 3  
compared to the RF jitter. To account for potential drifts,  
we regularly monitor the delay value corresponding to longitudinal overlap  
during the experiment.  
The arrival time of the electron bunch at the sample can also be affected  
by fluctuations in the accelerating voltage. The latter is supplied by a low-noise  
Matsusada Precision 100 kV power supply, which provides a stability  
better than 10 ppm, ensuring a time-of-flight jitter contribution after acceleration  
lower than 30 fs rms.  
Assuming Gaussian temporal profiles for both the FEL and the electron bunch,  
and neglecting slow drifts occurring during the acquisition time of the delay scan,  
the overall temporal resolution is given by the quadratic sum of the FEL  
and e-bunch pulse durations and their relative timing jitters.  
This value is largely dominated by the e-bunch duration and  
can be assumed to be approximately 500 fs.

\subsection*{Samples}
The polycrystalline gold (p-Au) self-standing nanometric foil, supported by a 
steel ring (inner diameter: 10 mm; outer diameter: 17 mm), was purchased from 
the Lebow Company (https://lebowcompany.com). The single-crystalline gold 
(c-Au) specimen, supported by a metallic grid, was obtained from SPI Supplies 
(https://www.2spi.com).

\subsection*{Electron detector}
A Timepix3 ``Cheetah QUAD'' pixellated direct electron detector (by Amsterdam Scientific Instruments \cite{ASI})
is mounted approximately 45 cm downstream of the sample to measure the electron  
diffraction pattern after the interaction between the electrons and the sample.  
The Cheetah QUAD detector features a $512 \times 512$ pixel array with a pixel  
size of 55 $\mu$m \cite{ASI}. For each electron hitting a pixel, the  
time of arrival is determined with a resolution of 1.56~ns. Additionally, the  
``time over threshold'' is recorded, which measures the amount of energy  
deposited in the pixel. By setting the threshold well below the known electron  
beam energy, each electron can be detected virtually without noise.  
The Timepix3 detector allows data acquisition at speeds up to 1700 frames  
per second. Acquired detector frames are saved in HDF format by the TANGO  
acquisition system of FERMI, with each frame being assigned the corresponding  
FEL bunch number.  

\subsection*{Electron Diffraction Pattern Indexing}
Indexing of the powder electron diffraction (ED) pattern was performed by  
simulating the powder pattern for  \textit{fcc} gold ($p$-Au) using the two-dimensional (2D)  
pattern simulation capabilities \cite{ReiCra2011} available in the Powder  
Diffraction File (PDF-4+) \cite{GatBla2019}. Simulation of the ring features  
agreed closely with the experimentally observed powder ED pattern when  
crystallite sizes on the order of tens of angstroms were used. The simulation  
facilitated the identification of the Miller indices associated with each ring in  
the experimental powder pattern.

Indexing of the gold \textit{fcc} single-crystal ($c$-Au) ED pattern was undertaken 
by measuring the lengths  
from the primary beam to the three brightest ED spots, and the angles between  
these ED spots using the primary beam as the vertex. The lengths and angles were  
entered into the program ED-Index (unpublished) along with a lattice parameter for  
nanocrystalline Au (4.0778~\AA{} \cite{RoeKoe2014}) to generate matches between  
the observed length ratios/angles and the calculated ones for the cubic unit cell.  
Tolerances of 2.5\% and 2.5~deg were used for the length ratios and angles,  
respectively, as criteria for successful indexing. The zone axes for possible  
patterns were calculated for each solution as the cross-product of the indices  
assigned to the ED spots. The calculations suggested a [130] zone axis for the  
single-crystal ED pattern.  
The indices assigned to the three ED spots belonged to the (200) and (311)  
families of planes, and were consistent with the ring indices of the powder ED  
pattern. The calculated angle between the predicted zone axis and the [100]  
normal axis of the Au sample was 18.4~deg, which was consistent with the  
experimental geometry sketched in Fig. \ref{fig_setup}.

\subsection*{Fit procedure}
The multiparametric fits of the experimental data presented in Fig. \ref{fig_expres}-\ref{fig_Braggpeak} 
were carried out using Gnuplot. The fit of the Bragg peaks (220), (311), and (331)/(420) 
associated with the $p$-Au sample was obtained by minimizing the residual between the 
radially integrated spectral profile and three Gaussian curves, after linear background removal.
The relative variation of the best-fit parameters of the (311) peak 
(width, intensity, and radial distance from the primary electron beam) 
is reported in Fig. \ref{fig_expres}c for various pump-probe delays.
The fit of the  ($\bar{3}1\bar{1}$) Bragg peak associated with the $c$-Au sample 
was carried out using a two-dimensional Pseudo-Voigt function with the weight
parameter $\eta$ set to 0.5.	
The relative variation of the best-fit parameters of the ($\bar{3}1\bar{1}$) Bragg peak  
is reported in Fig. \ref{fig_expres}f.

\begin{table}[h]
	\centering
	\begin{threeparttable}
		\begin{tabular}{@{}ll@{}}
			\toprule
			Fit parameter &  best fit value \\
			\midrule
			$\gamma_{\mathrm{i}}$	   	& $ -0.19 \pm 0.01$       	\\
			$\tau_{\mathrm{i}}$	   		& $ 2.0 \pm 0.2$ ps     \\
			$\gamma_{\mathrm{w}}$		& $ 0.11 \pm 0.01$   		\\
			$\tau_{\mathrm{w}}$			& $ 1.8 \pm 0.6$ ps  	\\
			$t_0$	    				& $ 139.6 \pm 0.1$ ps		\\	
			\bottomrule
		\end{tabular}
		\caption{Fit parameters for the time dynamics illustrated in Fig. \ref{fig_expres}c }\label{tab_fit_pAu}%
	\end{threeparttable}
\end{table}

In Fig. \ref{fig_expres}c, the datasets of the (311) peak width and intensity relative variation
were fitted simultaneously using asymptotic exponential functions:
		\begin{subequations} \label{fit_fun_pAu}
		\begin{empheq}{gather}
			f_{\mathrm{i}}(t)  = \gamma_{\mathrm{i}} \cdot (1-1/\exp( (t-t_0)/\tau_{\mathrm{i}} )),  \label{f_pAu_h} \\ 
			f_{\mathrm{w}}(t)  = \gamma_{\mathrm{w}} \cdot (1-1/\exp( (t-t_0)/\tau_{\mathrm{w}} )),  \label{f_pAu_w}
		\end{empheq}
	\end{subequations}
where $f_{\mathrm{i}}(t)$ fits the relative variation of the peak intensity as a  
function of time, and $f_{\mathrm{w}}(t)$ fits the relative variation of the peak  
width. Both functions tend to zero as $t \to 0$ and are defined as zero for  
negative pump-probe delays ($t \leq 0$). The fit parameter $t_0$ is associated with the 
position ($t$) of the optical delay line of the SLU fs-laser which adjusts the arrival time 
of the electron bunch. 
The temporal overlap between pump and probe corresponds 
to the condition: $\textit{delay}=t-t_0= 0$.

\begin{table}[h]
	\centering
	\begin{threeparttable}
		\begin{tabular}{@{}ll@{}}
			\toprule
			Fit parameter &  best fit value \\
			\midrule
			$\nu$						& $ 0.82 \pm 0.01   $ rad/ps	\\
			$\beta_{\mathrm{i}}$	    & $-0.41 \pm 0.01   $   		\\
			$\beta_{\mathrm{w}}$	    & $ 0.24 \pm 0.02   $   		\\			
			$\tau_{\mathrm{i}} $	    & $ 3.1 \pm 0.1   $ ps 		\\
			$\tau_{\mathrm{w}} $	    & $ 4.2 \pm 1.0   $ ps		\\
			$\tau_{\mathrm{i}}'$	    & $ 19.7 \pm 1.5  $ ps 		\\
			$\tau_{\mathrm{w}}'$	    & $ 75.2 \pm 38.9 $ ps		\\
			$\tau_{\mathrm{i}}''$	    & $  7.0 \pm 0.4  $ ps 		\\
			$\tau_{\mathrm{w}}''$	    & $ 16.6 \pm 8.8  $ ps		\\
			$t_0$	    				& $ 133.8 \pm 0.1  $ ps		\\
			\bottomrule
		\end{tabular}
		\caption{Fit parameters for dynamics illustrated in Fig. \ref{fig_expres}f }\label{tab_fit_cAu}%
	\end{threeparttable}
\end{table}

The analytical functions used to model the experimental dynamics of the sample $c$-Au in Fig. \ref{fig_expres}f are:
	\begin{subequations} \label{fit_fun_cAu}
		\begin{empheq}{gather}				
	\mathcal{B}_{\mathrm{i}}(t)  = \beta_{\mathrm{i}} \cdot (1-1/\exp( t-t_0/\tau_{\mathrm{i}} )), \label{bl_cAu_i} \\
	\mathcal{B}_{\mathrm{w}}(t)  = \beta_{\mathrm{w}} \cdot (1-1/\exp( t-t_0/\tau_{\mathrm{w}} )),  \label{bl_cAu_w} \\
	\mathcal{S}_{\mathrm{i}}(t)  = \sin ( \nu \cdot (t - t_0) - \pi )       , \label{sn_cAu_i} \\
	\mathcal{S}_{\mathrm{w}}(t)  = \sin ( \nu \cdot (t - t_0) )             , \label{sn_cAu_w}\\ 
	\mathcal{E}_{\mathrm{i}}(t)  =  (1-1/\exp((t-t_0)/\tau'_{\mathrm{i}} ))  \cdot 1/\exp((t-t_0)/\tau''_{\mathrm{i}} ) ,  \label{E_cAu_i}\\
	\mathcal{E}_{\mathrm{w}}(t)  =  (1-1/\exp((t-t_0)/\tau'_{\mathrm{w}} ))  \cdot 1/\exp((t-t_0)/\tau''_{\mathrm{w}} ) , \label{E_cAu_w} \\
	\phi_{\mathrm{i}}(t)   = \mathcal{S}_{\mathrm{i}}(t) \cdot \mathcal{E}_{\mathrm{i}}(t) + \mathcal{B}_{\mathrm{i}}(t),  \label{phi_cAu_i} \\
	\phi_{\mathrm{w}}(t)   = \mathcal{S}_{\mathrm{w}}(t) \cdot \mathcal{E}_{\mathrm{w}}(t) + \mathcal{B}_{\mathrm{w}}(t),   \label{phi_cAu_w} 
		\end{empheq}
	\end{subequations}
where $\mathcal{B}(t)$ is the exponential baseline, $\mathcal{S}(t)$ is the oscillating  
signal, and $\mathcal{E}(t)$ is the signal envelope. The labels ``$\text{i}$'' and  
``${\mathrm{w}}$'' indicate the peak intensity and width, respectively.  
These functions tend to zero as $t \to 0$ and are defined as zero for negative  
pump-probe delays ($t \leq 0$). The functions $\phi_{\mathrm{i}}(t)$ and  
$\phi_{\mathrm{w}}(t)$ are used to carry out a multibranch Gnuplot fit, allowing  
the simultaneous fitting of the datasets for intensity and width relative  
variation shown in Fig. \ref{fig_expres}f.  
In this fit, the angular frequency $\nu$ of the oscillations is kept the same for both  
intensity and width, while the phase is invariant and set to $-\pi$ for the  
intensity and to $0$ for the width. 
	    
	    \begin{table}[h]
	    	\centering
	    	\begin{threeparttable}
	    		\begin{tabular}{@{}ll@{}}
	    			\toprule
	    			Fit parameter & best fit value \\
	    			\midrule
	    			$\nu$					& $0.82 \pm 0.01$ rad/ps\tnote{$\dagger$}  \\
	    			$\beta_{\mathrm{w}}$	& $0.64 \pm 0.01$ \AA$^{-1}$ \\	
	    			$\tau_{\mathrm{w}}$		& $2.5 \pm 0.3$ ps \\
	    			$\tau_{\mathrm{w}}'$	& $31.4 \pm 14.0$ ps \\
	    			$\tau_{\mathrm{w}}''$	& $15.6 \pm 7.5$ ps \\
	    			$t_0$					& $133.8 \pm 0.1$ ps\tnote{$\dagger$} \\
	    			\bottomrule
	    		\end{tabular}	
    		\begin{tablenotes}
	    		\footnotesize
	    		\item[$\dagger$] Fitted values taken from Table~\ref{tab_fit_cAu}
    		\end{tablenotes}
	    		\caption{Fit parameters for the dynamics of the liquid $S(q)$ peak intensity 
	    			illustrated in Fig. \ref{fig_Braggpeak}i}\label{tab_fit_Sq}%
	    	\end{threeparttable}
	    \end{table}

Finally, the temporal dynamics of the liquid gold $S(q)$ integrated intensity
(Fig.~\ref{fig_Braggpeak}i), obtained from the area of a best-fit Gaussian 
(see Supplementary Information for details), were modeled using Eqs.~\ref{bl_cAu_w}, \ref{sn_cAu_w}, \ref{E_cAu_w}, and~\ref{phi_cAu_w}, the same expressions used to fit the Bragg peak width dynamics, by holding $\nu$ and $t_0$ fixed at the values determined for the ($\bar{3}1\bar{1}$) Bragg peak (Table~\ref{tab_fit_cAu}).

\subsection*{Numerical Simulations}

\noindent\textbf{The TTM model.} 
Upon EUV FEL irradiation, a strongly nonequilibrium electron distribution 
is generated within the first few femtoseconds after excitation and subsequently relaxes 
to a Fermi–Dirac distribution on sub-picosecond timescales 
via rapid electron–electron scattering \cite{NdiWeb2022}. 
The ionic system reaches thermal equilibrium with the electrons after several tens  
of picoseconds. This leads to a transient nonequilibrium state between the  
lattice and electron subsystems, characterized by different temperatures.  

This regime can be described by the so-called Two-Temperature Model (TTM),  
where the temperature of each subsystem is solved using the following nonlinear  
coupled differential equations \cite{AniKap1974b}:  
	\begin{subequations} \label{TTM}
		  \begin{empheq}{gather}
			C_e \partial_t T_e + \nabla\cdot \textbf{Q}_e = -G_{\textrm{e-ph}}(T_e - T_\ell) + S_e \, , \label{ttm electrons} \\ 
			C_\ell \partial_t T_\ell + \nabla\cdot \textbf{Q}_\ell= G_{\textrm{e-ph}}(T_e - T_\ell) \, , \label{ttm lattice}
			  \end{empheq}
	\end{subequations}
where $T_e$ and $T_\ell$ are the electronic and lattice temperatures, 
$\textbf{Q}_e = \kappa_e (T_e) \nabla T_e $ and $\textbf{Q}_\ell = \kappa_\ell (T_\ell) \nabla T_\ell $ are the heat fluxes, 
$G_{\textrm{e-ph}}$ is the electron-phonon coupling parameter and $\kappa_i, ~ i = \{e, \ell\}$ are the thermal conductivity functions which, for the electrons, are approximated by \cite{AniRet1997}:
\begin{equation}
	\kappa_e = C \frac{(\textit{v}^2 + 0.16)^{5/4}(\textit{v}^2 + 0.44)\textit{v}}{(\textit{v}^2 + 0.092)^{1/2}(\textit{v}^2 + b\textit{v}_\ell)} \, , \label{elethermcond}
\end{equation}
with $\textit{v} = k_B T_e/\epsilon_F$, $\textit{v}_\ell = k_B T_\ell/\epsilon_F$, 
where $\epsilon_F$ is the Fermi energy, $C = 353$ W/Km and $b = 0.16 $ are constants from experimental data.

The values of \( C_\ell \) and \( G_{\textrm{e-ph}} \) are taken from tabulated data \cite{LinZhi2008} and are accounted for in terms of \( T_e \), \( T_\ell \), and \( n_e \). The description of fast electron heat conduction can be approximated either as in Eq. \ref{elethermcond} or by a more sophisticated 
representation \cite{PetIno2015}. In the present modeling, both approaches were 
tested, yielding no tangible difference, as the temperature gradients within 
the computational cell were negligible.
		
\vspace{\baselineskip}
\noindent\textbf{The MD-TTM model.} To simulate phase transitions and study the  
atomic structure, we performed numerical simulations using the combined  
Molecular-Dynamics Two-Temperature Model (MD-TTM). In this model, the TTM is  
incorporated as an energy balance between the electrons and lattice within  
molecular dynamics simulations of the atoms. This is achieved by substituting  
Eq. \ref{ttm lattice} with the MD equations of motion for the atoms.  

It is important to note that our TTM-MD scheme employs an interatomic potential independent of the electronic temperature. 
While this can represent a limitation under certain conditions, such as extremely high electron temperatures 
or sub-picosecond dynamics, this approach is effective for simulating the tens of ps dynamics observed in our experiments, 
which occur under a relatively low excitation level positioned just above the melting threshold.
Indeed, effects on the electronic structure of gold following intense laser excitation, such as bond hardening 
\cite{ErnHar2009,DesOfo2024}, are typically observed at electronic temperatures ($T_e \gtrsim 25000 K$) 
considerably higher than those reached in the present study ($T_e^{\textrm{max}} \simeq$ 8500 K for 0.18 MJ/kg). 
Any bond softening in gold suggested by some theoretical work 
\cite{DarGir2013} would be significantly smaller than in covalent systems like Si \cite{BauGar2024} 
and would result only in a minor correction to the initial melting timescale, without impacting the subsequent 
dynamics on the scale of tens of picoseconds.

A coupling term is introduced to account for the energy exchange  
between the electrons and the lattice. The MD-TTM equations are expressed as  
follows \cite{IvaZhi2003}:  
	\begin{subequations}
	\begin{empheq}{gather}
			C_e (T_e) \partial_t T_e = \frac{\partial}{\partial z} \left( K_e (T_e) \frac{\partial}{\partial z} T_e \right) - G(T_e - T_\ell) + S(z,t), \label{MDTTM elec}\\
			m_i \frac{\partial^2 \textbf{r}_i}{\partial t^2} = \mathbf{F}_i+\xi m_i \textbf{v}_i^T, \label{MDTTM lattice}
	 \end{empheq}
	\end{subequations}
where the electron-phonon coupling term is averaged over $n$ TTM time steps and is defined as:
	\begin{equation}
		\xi = \frac{1}{n} \sum^n_{\textrm{k=1}} GV_n(T_e^k - T_\ell) / \sum_i m_i(\textbf{v}_i^T)^2.    
	\end{equation}
The source term S(z,t) in Eq. (\ref{MDTTM elec}) describes the laser energy deposition and is modeled as a Gaussian distribution in space and time with exponential attenuation along the depth of the foil:
\begin{equation}
	\vec{\nabla} \cdot \vec{S} =
	F_{\text{inc}}\, \alpha_{\text{abs}}\, (1 - R)\, e^{\alpha_{\text{abs}} z}\,
	e^{-\frac{2(x^2 + y^2)}{r_{\text{las}}^2}}\, \frac{1}{\tau}\sqrt{\frac{\sigma}{\pi}}\,
	e^{-\sigma \frac{(t - t_0)^2}{\tau_{\text{las}}^2}} \, ,
	\label{sourceterm}
\end{equation} 
where $F_{\text{inc}}$ is the incident laser fluence, $\alpha_{\text{abs}}$ the optical absorption coefficient, $R$ the reflectivity, $r_{\text{las}}$ the laser spot radius, $t_0$ the arrival time of the pulse maximum, and $\tau_{\text{las}}$ the pulse duration. The dimensionless constant $\sigma = 4ln(2)$ ensures that $\tau_{\text{las}}$ corresponds to the full width at half maximum of the temporal intensity profile.

Given that the laser spot size is typically much larger than the penetration  
depth achieved by laser heating, the electron temperature distribution in bulk  
materials is modeled using a one-dimensional diffusion equation.  
In Eq. \ref{MDTTM lattice}, $m_i$ and $\textbf{r}_i$ represent the mass  
and position of the $i$-th atom, respectively, while $\textbf{F}_i$ denotes the  
force acting on that atom. The coupling term in this model is designed to  
distinguish between the thermal velocities of atoms, $\textbf{v}_i^T$, and the  
velocities associated with their collective motion. This approach eliminates  
the need for prior knowledge of the lattice heat capacity, which is generally  
temperature-dependent.  

The finite difference discretization cells correspond to specific volumes in  
the MD system. Within each cell, the lattice temperature $T_\ell$ and the coefficient  
$\xi$ are defined for a volume $V_N$, with the summation $\sum_i$ performed over  
all atoms in that cell. 
The choice of the mesh is justified, on one hand, by its minimization for efficient 
neighbor list search and force calculation in the MD part. On the other hand, 
the cell must be large enough to allow for a statistical description 
(under the quasi-equilibrium assumption) to reliably determine macroscopic quantities. 
An additional constraint arises from the TTM component of the combined method, 
as it requires balancing TTM resolution and CPU time step to process the MD-TTM 
system over one MD time step.
The expansion and, at higher fluences, the disintegration of the irradiated region, 
as predicted by the MD component, are incorporated into the continuum TTM part of 
the model by scaling the TTM parameters with the relative density.
The maximum time step in the finite difference method is typically smaller than  
that used in the MD equations of motion ( Eq. \ref{MDTTM lattice} ). To synchronize  
the two parts of the combined model, time steps are selected so that one MD  
time step corresponds to an integer multiple of the finite difference time  
steps, $\Delta t_{\textrm{MD}} = n \Delta t_{\textrm{FD}}$.  
In each finite difference cell, the energy exchange between the electrons and  
the lattice due to electron-phonon coupling is accumulated over $n$ finite  
difference steps:  
\begin{equation}
\Delta E^{\textrm{e-ph}} = \sum^n_{\textrm{k=1}}\Delta t_{\textrm{FD}} G V_N  
(T^k_e - T_\ell).
\end{equation}
This accumulated energy is then transferred to the atomic motion in the  
corresponding part of the MD system via the coupling term added to the MD  
equations of motion, Eq.\ref{MDTTM lattice}.  

The total energy of the system is the sum of contributions from the electron  
thermal energy $E_e$, the kinetic and potential energies The  
liquid phase fraction is calculated using the Central Symmetry Parameter (CSP).  
All thermal and elastic properties of the lattice, such as lattice heat  
capacity, elastic moduli, coefficient of thermal expansion, melting temperature,  
and their temperature and pressure dependencies, are determined by interatomic  
interactions described using the embedded-atom method (EAM).  
The appropriate parametrization of the EAM potential was confirmed 
in preliminary liquid-crystal coexistence simulations and a series of constant 
temperature/pressure simulations, aimed at reproducing the experimental values 
of c-Au properties.  
The accuracy of 99\% in reproducing these properties allows for a direct comparison 
of the modeling results with incremental measurements.
Furthermore, the microscopic variables about our system calculated from the  
molecular dynamics approach allow us to obtain various macroscopic parameters,  
such as temperature, pressure and density. The kinetic temperature of atoms (which is  
the same as the thermodynamic temperature, in equilibrium) can be found using  
the virial theorem. One gets \cite{Lip2016}:  
	\begin{equation}
		T_{\text{kin}} = \frac{2}{k_B (3N - N_c)} \frac{1}{2} \sum_{i=1}^{N} m_i \Vec{v}_i^2
	\end{equation}
	where $N$ is the number of particles in the system, $N_c$ is the number of additional global constraints on the system.
	The pressure on the other hand is calculated using the virial equation which leads to:
	\begin{equation}
		P = \frac{Nk_B T}{V} + \frac{1}{3V}\left< \sum_{i=1}^{N} \Vec{r}_i \cdot \Vec{F}_i^{\text{int}} \right>.
	\end{equation}

The parameters used in our simulations are taken from the work of Lin,
Zhigilei, and Celli \cite{LinZhi2008}, who obtained that in noble metals such as Au, both
the electron–phonon coupling $G(T_e)$ and the electronic heat capacity $C_e(T_e)$
increase substantially under intense irradiation owing to thermal
excitation of d-band electrons. Our results show that, due to the small
sample thickness ($\simeq$ 20 nm), the high electronic thermal
conductivity rapidly homogenizes the electron temperature across the entire
system modeled by the MD-TTM on sub-picosecond timescales. Lateral heat
diffusion is treated separately at the continuum level using
two-dimensional cylindrical TTM simulations that span the full excitation
area. Our modeling therefore explicitly incorporates electron-lattice
energy exchange through temperature-dependent $C_e(T_e)$, $G(T_e)$ \cite{LinZhi2008}, and
electronic thermal conductivity $\kappa_e(T_e)$ taken from ref. \cite{PetIno2015}.

Phase-dependent variations of the electronic thermal conductivity $\kappa_e$ were explicitly included 
in the TTM part of our simulations. In each cell we distinguish between crystalline and liquid contributions, $k_e^{cr}$ and $k_e^{l}$, which depend on $T_e$, $T_{ph}$ and $\rho/\rho_0$. The effective conductivity is locally averaged according to the solid-liquid fraction determined by the CSP parameter. 
In contrast, the electron-phonon coupling $G$ was not treated as phase dependent. 
In our case, the absorbed fluence is close to the melting threshold, so the lattice temperature 
oscillates around the melting temperature and the electronic temperature remains relatively low. 
In this regime, the difference between $G$ in solid and liquid gold is negligible 
and the liquid–crystal phase transition does not noticeably modify the electron–phonon energy exchange. 
Finally, structural and orientation effects (e.g. grain boundaries or different crystallographic orientations) 
on $k_e$ and G were not included, but they do not affect the pressure-driven breathing motion and 
recrystallization dynamics discussed above on the picosecond time scales considered here.

\vspace{\baselineskip}
\noindent\textbf{Large scale samples.} 
Although the MD-TTM model can simulate large-scale samples, it was not possible 
to model the entire sample used in the experiment. Considering the Gaussian 
intensity distribution across the laser spot on the sample surface, we thus 
limit the simulated area to a region where the fluence is high enough to induce 
melting but not sufficient to reach the ablation or evaporation threshold. 
This condition is fulfilled at the tails of the FEL pump pulse.
The simulations presented here are performed for free-standing thin Au foils 
with an \textit{fcc} crystal structure, (100)-oriented, where free boundary 
conditions are applied at both surfaces of the foil. Periodic boundary 
conditions are imposed in the direction parallel to the free surfaces.  
These conditions simulate a situation where the temperature and pressure 
gradients in that particular direction can be neglected within the computational 
cell, allowing for a homogeneous energy distribution to be considered for the electrons.

The crystal structure is generated with a total of 11,669,056 atoms, occupying  
a total volume of $100 \times 100 \times 20$ nm$^3$. Other thicknesses were used  
during our study, ranging from 8 nm to 33 nm. A cell size of $10.52$ \AA~and a  
time step of $2.5$ fs are used for the MD calculations. For the continuum model,  
the time step is $1.13 \times 10^{-2}$ fs.  
The TTM mesh is chosen to match the exact dimensions of the MD cell and 
to optimize the time step for both the  MD and TTM simulations.
Additionally, the TTM mesh is tuned to balance spatial 
resolution with the reduction of MD noise caused by the limited number of atoms 
in each MD cell. This ensures high computational efficiency.
Once the monocrystal sample is generated, velocities are distributed to all  
atoms to correspond to a temperature of $293 ~\textrm{K}$. The material is  
then allowed to relax for $3 ~\textrm{ps}$ so that kinetic and potential  
energies are distributed according to the virial theorem (with periodic  
boundary conditions in $x$, $y$, and $z$).  
Subsequently, the periodicity of the boundaries in the $z$-direction is  
removed, and the sample is allowed to expand and relax for an additional  
$2 ~\textrm{ps}$ to reach its equilibrium state. The sample is now ready for  
productive runs using ultrafast laser pulses.  

Regarding the polycrystalline sample, the volume and average grain size are  
defined to determine the number of grains composing the foil. Each grain is  
generated with an \textit{fcc} lattice structure, rotated, and cut randomly (using a  
random number table) to form the full polycrystalline foil.  
After generating atomic coordinates, velocities equivalent to very low  
temperatures (tens of Kelvins) are assigned to avoid explosive atomic jumps  
caused by overlaps or small distances during generation. The sample is relaxed  
for a few picoseconds. Using the Berendsen thermostat, the sample temperature  
is slowly elevated to the desired level.  
Another run is executed to achieve zero pressure within the lattice while  
maintaining constant temperature. Finally, the periodicity in the $z$-direction  
is removed, and the sample is relaxed one last time before productive runs.

\vspace{\baselineskip}
\noindent\textbf{Electron cooling.} In the experiment, the lateral heat  
conduction plays a significant role in cooling down the edges of the spot.  
However, this effect was not implemented in our simulations. To make the  
modeling more realistic, it was necessary to manually add a heat sink for the  
electrons to simulate the large area of the real sample.  
This was achieved by running a separate set of 2D TTM simulations with the  
same parameters as the experiment: a cylindrical sample with a diameter of  
$400~\textrm{nm}$, a laser pulse with a $70~\textrm{nm}$ width, and a fluence  
of $500 ~\textrm{mJ/cm}^2$. These simulations provide a more accurate  
evolution of the electronic temperature distribution at different distances  
from the center of the laser spot, accounting for thermal diffusion.  
Thus, after $t = 27 ~\textrm{ps}$, where the electron and lattice subsystems  
are nearly in thermal equilibrium ($T_\ell \approx T_e$), the simulations  
continue using the electron temperature distribution from the 2D TTM  
simulations.  
To consistently account for lateral heat diffusion within the MD–TTM framework, 
we complement the atomistic cell with large-scale two-dimensional TTM calculations 
of a free-standing Au foil irradiated by the FEL beam. In these simulations, 
the coupled electron and lattice temperatures
$T_e(r,z,t)$ and $T_\ell(r,z,t)$ are solved on a cylindrical domain with a radius of about 125 $\mu$m
that spans the full FEL-excited area, so that radial heat flow is treated explicitly 
at the continuum level. From the resulting electron temperature field, 
we extract the position- and time-dependent profile $T_e(r,t)$ and use the value at 
the radial position corresponding to the coexistence fluence as the driving 
electronic temperature for the MD–TTM cell ($100 \times 100 \times 20 nm^3$) 
after electron–phonon equilibration. In this way, the atomistic simulation experiences 
a realistic cooling dynamics induced by lateral thermal diffusion in the extended foil, 
rather than by an artificial local sink within the MD domain.

\vspace{\baselineskip}
\noindent\textbf{Structure factor calculation.} \label{sec:diffraction peaks}  
Given that we have access to the precise positions of all atoms throughout our  
molecular dynamics simulations, it is possible to compute the time-dependent  
structure factor, which is directly comparable to experimentally measured  
values. 
For a given scattering vector $q$, we define the structure factor \cite{HolMor1991}:  
	\begin{equation}
		F_{hkl}(q,t) = \frac{1}{N} \sum_{j=1}^{N} e^{i \mathbf{q} \cdot \mathbf{r}_j(t)}    
	\end{equation}
where $ i $ is the imaginary unit, $ \mathbf{r}_j(t) $ is the position vector of atom $ j $ at time $ t $, 
$ N $ is the total number of atoms, and $ \mathbf{q} $ is the scattering vector. The scattering vector $ \mathbf{q} $ 
is given by:
	\begin{equation}
		\mathbf{q} = \left(\frac{2\pi n_x h}{L_x}, \frac{2\pi n_y k}{L_y}, \frac{2\pi n_z l}{L_z}\right)
	\end{equation}
where $ n_x $, $ n_y $, $ n_z $, $h$, $k$ and $l$ are all integers, and $ L_x $, $ L_y $, and $ L_z $ 
are the dimensions of the simulated sample. 
A specific Bragg reflection is chosen via ($n_x$,$n_y$,$n_z$) = ($hN_x$, $kN_y$, $lN_z$), such that the vector $q$ coincides with the corresponding reciprocal-lattice vector (or with its nearest allowed grid point). 
Here $(hkl)$ denotes the Miller indices and ($N_x$, $N_y$, $N_z$) are the number of unit cells in each direction.

The intensity of the diffraction peaks is proportional to the square of the magnitude of the structure factor.
Thus, the intensity $ I_{hkl}(q,t)(t) $ associated with a particular set of Miller indices $(hkl)$ is given by:
	\begin{equation}
		I_{hkl}(q,t) = |F_{hkl}(q,t)(t)|^2 \label{Ihkl}
	\end{equation}
For each selected reflection, a one-dimensional diffraction profile $I(q_z,t)$ is computed by fixing $q_x$, $q_y$ 
at their Bragg values and scanning $q_z$. The resulting profile is then fitted with a single peak function using non-linear least squares. Both a pseudo-Voigt line shape, i.e., a Gaussian–Lorentzian mixture, and a simple Gaussian have been tested retaining the model with the smaller residual. In the pseudo-Voigt case, the effective FWHM and mixing parameters are obtained from the Gaussian and Lorentzian widths following the standard pseudo-Voigt approximation
(details in the Supplementary Information). From the best-fit curve the peak position, 
integrated amplitude, and FWHM, are extracted which provide the time-dependent peak shift, intensity, 
and broadening values illustrated in Fig. \ref{fig_simul}c.
The expression (\ref{Ihkl}) enables calculation of the intensities of the diffraction peaks over time, 
providing valuable insight into the dynamic behavior of the crystal structure during the simulation. 
\vspace{\baselineskip}

\vspace{\baselineskip}
\begin{small}
\noindent\textbf{Acknowledgments}
The FERMI team is acknowledged for assistance in setup preparation activities 
and during FEL experiments.  
Alessandro Gessini, Matteo Zamolo and Fabio Galassi are acknowledged for building  
the lead radioprotection shield around the electron gun.
M.E.G. acknowledges support by the Deutsche Forschungsgemeinschaft (DFG) through 
the projects GA 465/27-1 and GA 465/32-1.
The simulations were performed at the Lichtenberg Super Computer Facility TU-Darmstadt.
\end{small}

\vspace{\baselineskip}
\begin{small}
\noindent\textbf{Author contributions}
E.P. conceived the experiment with input from J.L., C.S., M.T., L.G.. 
E.P., C.S., M.T., G.K., G.C., X.F.D.S., R.M., L.F., F.B., M.M., H.v.D. performed the experiment.
G.C. carried out the preliminary data analysis under the supervision of E. P and F. B..
E.P. carried out the final refined data analysis.
M.E.G. and D.I. conceived the theoretical modeling and simulations, 
which were carried out by O.B. and B.B..
J.W.R. carried out the indexing of the diffraction patterns.
E.P. wrote the paper with input from all authors.
\end{small}

\end{appendices}

\clearpage


\section*{Supplementary material}

Supplementary Information for

# Evidence of picosecond crystallization in gold


Emiliano Principi[1]*, Othmane Benhayoun[2] , Carlo Spezzani[1], Mauro Trovo[1], Gabor Kurdi[1], Giorgio Cortelli[3], Xavier F. D. Stragier[4,5], Joel W. Reid[4], Riccardo Mincigrucci[1], Laura Foglia[1], Filippo Bencivenga[1], Michele Manfredda[1], Harry van Doorn[5], Bernd Bauerhenne[2], Dmitry Ivanov[2,7], Federico Boscherini[6,3], Claudio Masciovecchio[1], Jom Luiten[5], Martin E. Garcia[2], Luca Giannessi[1,8]*

[1] *Elettra-Sincrotrone Trieste S.C.p.A, AREA Science Park – Basovizza, S.S. 14 km 163,5, Trieste, I-34149, Italy.*
[2] *Institute of Physics and CINSaT, University of Kassel, Heinrich-Plett-Strasse 40, Kassel, 34132, Germany.*
[3] *Dipartimento di Fisica e Astronomia “A. Righi”, Alma Mater Studiorum - Università di Bologna, viale C. Berti Pichat 6/2, Bologna, I-40127, Italy.*
[4] *Canadian Light Source, 44 Innovation Boulevard, Saskatoon, SK S7N 2V3, Canada.*
[5] *Eindhoven University of Technology, P.O. Box 513, Eindhoven, 5600 MB, The Netherlands.*
[6] *CNR - Istituto Officina dei Materiali (IOM), AREA Science Park - Basovizza, Edificio Q2 - S.S. 14 km 163,5, Trieste, I-34149, Italy.*
[7] *Lebedev Physical Institute of the Russian Academy of Sciences, 53 Leninsky Prospekt, Moscow, 119991, Russia*
[8] *INFN Laboratori Nazionali di Frascati, Via E. Fermi 54, Frascati (Roma), I-00044, Italy.*
** e-mails: emiliano.principi@elettra.eu; luca.giannessi@elettra.eu;*


---

## Contents

# 1. Supplementary Methods

## *1.1 Analysis of ultrafast dynamics of most intense Bragg peaks for c-Au and p-Au*

For both p-Au and c-Au, the intensity and width of Bragg peaks with sufficient intensity and free from significant overlap with neighboring reflections were fitted by the Gnuplot software using the functions defined in the *Methods* section (Eq. 1,2). All peaks exhibit time evolutions consistent with those reported for the most intense (311) reflection (see Supplementary Figs. 1,2). In p-Au, both peak intensity and width appear to follow a simple exponential trend, while the radial position (scattering angle $2\theta$) remains constant within experimental uncertainty. In c-Au, the dynamics consist of an exponential baseline modulated by an oscillatory component. All analyzed peaks yield – within uncertainty – the same oscillation frequency, fully consistent with a longitudinal acoustic standing wave. Similarly, no significant shift in $2\theta$ was detected for c-Au, with peak positions remaining invariant within experimental precision.

| | Peak $(\overline{3}1\overline{1})$ | Peak $(\overline{3}1\overline{3})$ | Peak (002) | Peak $(\overline{3}11)$ |
|---|---|---|---|---|
| $\nu$ (rad/ps) | *0.82 ± 0.01* | *0.81 ± 0.02* | *0.86 ± 0.01* | *0.87 ± 0.03* |
| $t_0$ (ps) | *133.8 ± 0.1* | *134.0 ± 0.2* | *133.8 ± 0.1* | *133.9 ± 0.2* |
| $\beta_i$ | *-0.41 ± 0.01* | *-0.32 ± 0.01* | *-0.23 ± 0.01* | *-0.26 ± 0.01* |
| $\beta_w$ | *0.24 ± 0.02* | *0.14 ± 0.01* | *0.17 ± 0.02* | *0.12 ± 0.02* |
| $\tau_i$ (ps) | *3.1 ± 0.1* | *3.4 ± 0.3* | *1.8 ± 0.3* | *2.3 ± 0.3* |
| $\tau_w$ (ps) | *4.2 ± 1.0* | *2.3 ± 1.2* | *1.2 ± 1.6* | *2.1 ± 1.8* |
| $\tau_i'$ (ps) | *19.7 ± 1.5* | *18.3 ± 2.4* | *24.0 ± 3.4* | *24.4 ± 7.2* |
| $\tau_w'$ (ps) | *75.2 ± 38.9* | *40.2 ± 15.7* | *92.7 ± 125.1* | *156.9 ± 335.6* |
| $\tau_i''$ (ps) | *7.0 ± 0.4* | *7.8 ± 0.5* | *11.1 ± 1.1* | *5.9 ± 1.3* |
| $\tau_w''$ (ps) | *16.6 ± 8.8* | *10.7 ± 2.4* | *18.5 ± 24.1* | *12.3 ± 23.7* |
| $\chi^2$ | *0.81* | *0.59* | *0.63* | *0.68* |
| AIC | *0.89* | *-9.74* | *-7.35* | *-4.78* |

**Supplementary Table 1. Best fit parameters for Bragg peaks of *c*-Au using Model A.** The data were fitted with a function consisting of an oscillatory component superimposed on an exponential baseline (see Supplementary Fig. 1a). The last two rows report the chi-square ($\chi^2$) and Akaike Information Criterion (AIC) values computed by Gnuplot for each fit.

| | Peak $(\overline{3}1\overline{1})$ | Peak $(\overline{3}1\overline{3})$ | Peak (002) | Peak $(\overline{3}11)$ |
|---|---|---|---|---|
| $t_0$ (ps) | *133.3 ± 0.6* | *133.7 ± 1.0* | *133.7 ± 0.5* | *132.9 ± 1.2* |
| $\beta_i$ | *-0.43 ± 0.02* | *-0.33 ± 0.02* | *-0.25 ± 0.02* | *-0.26 ± 0.01* |
| $\beta_w$ | *0.24 ± 0.13* | *0.14 ± 0.04* | *0.17 ± 0.06* | *0.12 ± 0.04* |
| $\tau_i$ (ps) | *4.2 ± 1.0* | *4.5 ± 1.6* | *2.4 ± 1.2* | *2.8 ± 1.1* |
| $\tau_w$ (ps) | *5.3 ± 6.9* | *3.8 ± 5.3* | *1.2 ± 4.5* | *3.3 ± 4.4* |
| $\chi^2$ | *21.6* | *6.2* | *5.9* | *2.0* |
| AIC | *109.1* | *66.7* | *64.8* | *28.2* |

**Supplementary Table 2. Best-fit parameters for the Bragg peaks of *c*-Au using Model B.** The data were fitted with a simple exponential function (see Supplementary Fig. 1b). The last two rows report the chi-square ($\chi^2$) and Akaike Information Criterion (AIC) values computed by Gnuplot for each fit.

Two fitting models have been employed: (A) an exponential function with a superimposed oscillatory term, and (B) a simple exponential function. For each dataset, the quality of the fits was assessed quantitatively using the reduced $\chi^2$ and the Akaike Information Criterion (AIC). The full results are reported below in Figs. S1-S2 and

Tables S1-S4. Note that the fit parameter $t_0$ is associated with the position ($t$) of the optical delay line of the SLU fs-laser which adjusts the arrival time of the electron bunch. The temporal overlap between pump and probe corresponds to the condition: $delay = t\text{-}t_0 = 0$.

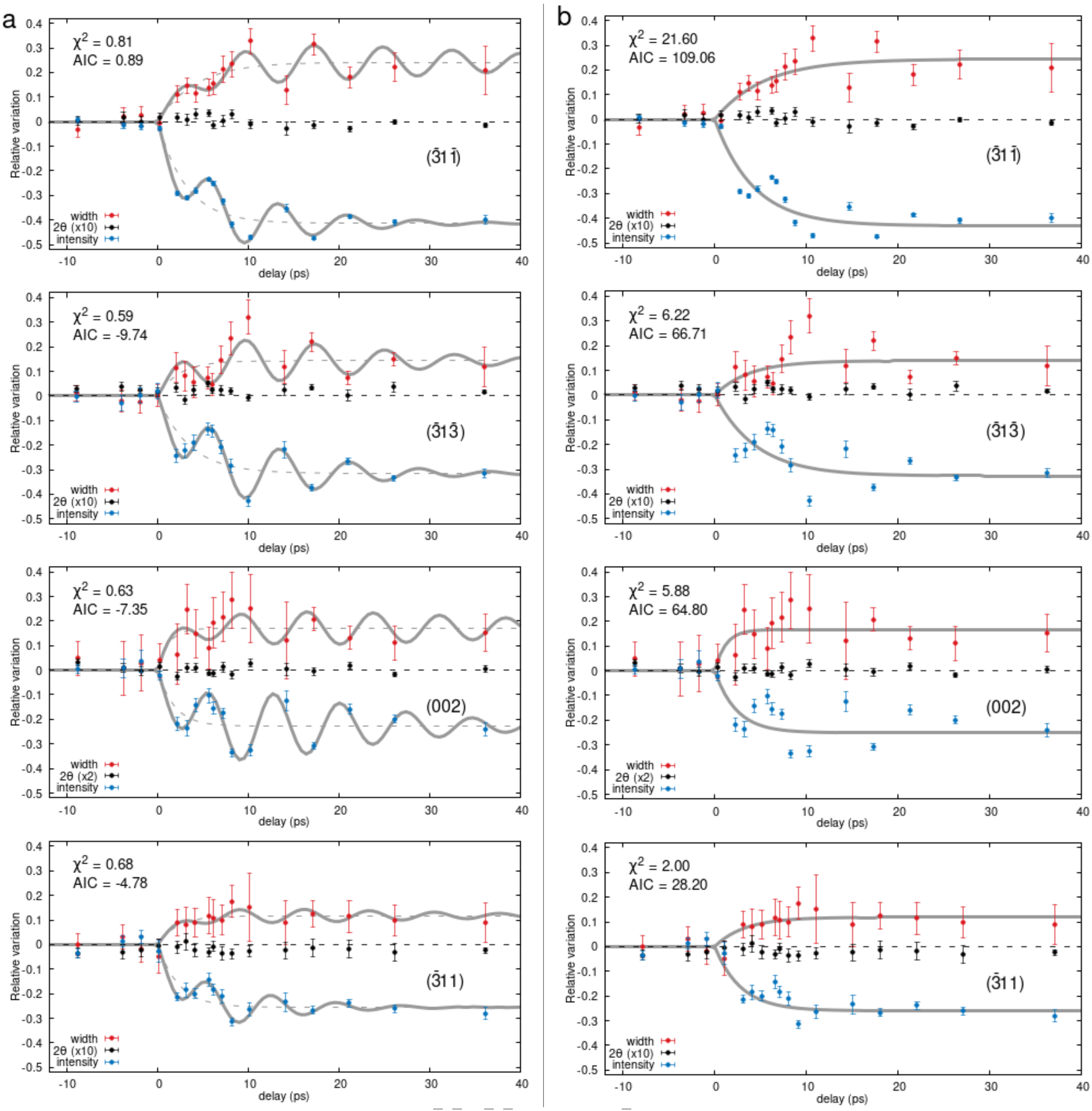


**Supplementary Figure 1. Fit of the dynamics of the $(\bar{3}1\bar{1})$, $(\bar{3}1\bar{3})$, (002), and $(\bar{3}11)$ Bragg peaks in *c*-Au**. Gray lines are the fitting curves. Data points correspond to the relative variations of the extracted parameters: blue for peak intensity, red for peak width, and black for the scattering angle (peak radial position), the latter scaled for readability. (a) Best fit using the functions defined by Eqs. 2a-2h (model A). (b) Best fit using simple exponential functions defined by Eq. 2a-2b (model B). Best fit parameters are reported in Supplementary Table 1 and 2.

For the c-Au samples, Model A consistently yields significantly lower AIC values and $\chi^2$ values close to unity, demonstrating that the inclusion of the oscillatory component provides a markedly superior description of the experimental dynamics.

| | Peak (311) | Peak (220) | Peak (331/420) |
| --- | --- | --- | --- |
| $\nu$ (rad/ps) | *0.79 ± 0.05* | *0.79 ± 0.06* | *0.80 ± 0.05* |
| $t_0$ (ps) | *139.5 ± 0.1* | *138.9 ± 0.2* | *138.7 ± 0.1* |
| $\beta_i$ | *-0.19 ± 0.01* | *-0.23 ± 0.01* | *-0.22 ± 0.01* |
| $\beta_w$ | *0.12 ± 0.01* | *0.12 ± 0.01* | *0.10 ± 0.01* |
| $\tau_i$ (ps) | *1.7 ± 0.2* | *2.3 ± 0.4* | *1.4 ± 0.2* |
| $\tau_w$ (ps) | *1.7 ± 0.5* | *1.2 ± 0.5* | *3.8 ± 1.3* |
| $\tau_i'$ (ps) | *9e16 ± 9e16* | *2e5 ± 1e12* | *2990 ± 16506* |
| $\tau_w'$ (ps) | *189 ± 189* | *679 ± 1609* | *1147 ± 3448* |
| $\tau_i''$ (ps) | *-829 ± 3e11* | *0.1 ± 1.4e5* | *5e5 ± 8e10* |
| $\tau_w''$ (ps) | *10 ± 9* | *241 ± 6206* | *1e5 ± 5e10* |
| $\chi^2$ | *0.28* | *0.46* | *0.23* |
| AIC | *-42.8* | *-22.4* | *-50.3* |

**Supplementary Table 3. Best fit parameters for Bragg peaks of *p*-Au using Model A.** The data were fitted with a function consisting of an oscillatory component superimposed on an exponential baseline (see Supplementary Fig. 2a). Unphysically large values and uncertainties for some oscillatory parameters reflect model overparameterization and poor convergence when fitting the dynamics. The last two rows report the chi-square ($\chi^2$) and Akaike Information Criterion (AIC) values computed by Gnuplot for each fit.

| | Peak (311) | Peak (220) | Peak (331/420) |
| --- | --- | --- | --- |
| $t_0$ (ps) | *139.6 ± 0.1* | *139.0 ± 0.1* | *138.7 ± 0.1* |
| $\gamma_i$ | *-0.19 ± 0.01* | *-0.23 ± 0.01* | *-0.22 ± 0.01* |
| $\gamma_w$ | *0.11 ± 0.01* | *0.12 ± 0.01* | *0.10 ± 0.01* |
| $\tau_i$ (ps) | *2.0 ± 0.2* | *2.3 ± 0.4* | *1.4 ± 0.2* |
| $\tau_w$ (ps) | *1.8 ± 0.6* | *1.2 ± 0.4* | *3.9 ± 1.3* |
| $\chi^2$ | *0.27* | *0.43* | *0.21* |
| AIC | *-47.4* | *-29.4* | *-57.3* |

**Supplementary Table 4. Best fit parameters for Bragg peaks of *p*-Au using Model B.** The data were fitted with a simple exponential curve (see Supplementary Fig. 2b). The last two rows report the chi-square ($\chi^2$) and Akaike Information Criterion (AIC) values computed by Gnuplot for each fit.

In contrast, for p-Au, Model B provides $\chi^2$ values comparable to those of Model A, while returning slightly lower AIC values. Adding an oscillatory component does not improve the fit quality and instead increases the AIC, demonstrating that the periodic term is not justified by the data. Any apparent oscillatory feature remains within the experimental noise level (Supplementary Fig. 2a). Moreover, applying Model A to *p*-Au results in clear overparameterization and poor convergence, as evidenced by unphysically large values and unbounded uncertainties for the oscillatory envelope parameters (Supplementary Table 3). We therefore conclude that while the *c*-Au dynamics are best described by an exponential relaxation modulated by a coherent oscillation, a simple monotonic exponential model is more effective and quantitatively sufficient to capture the behavior of *p*-Au.

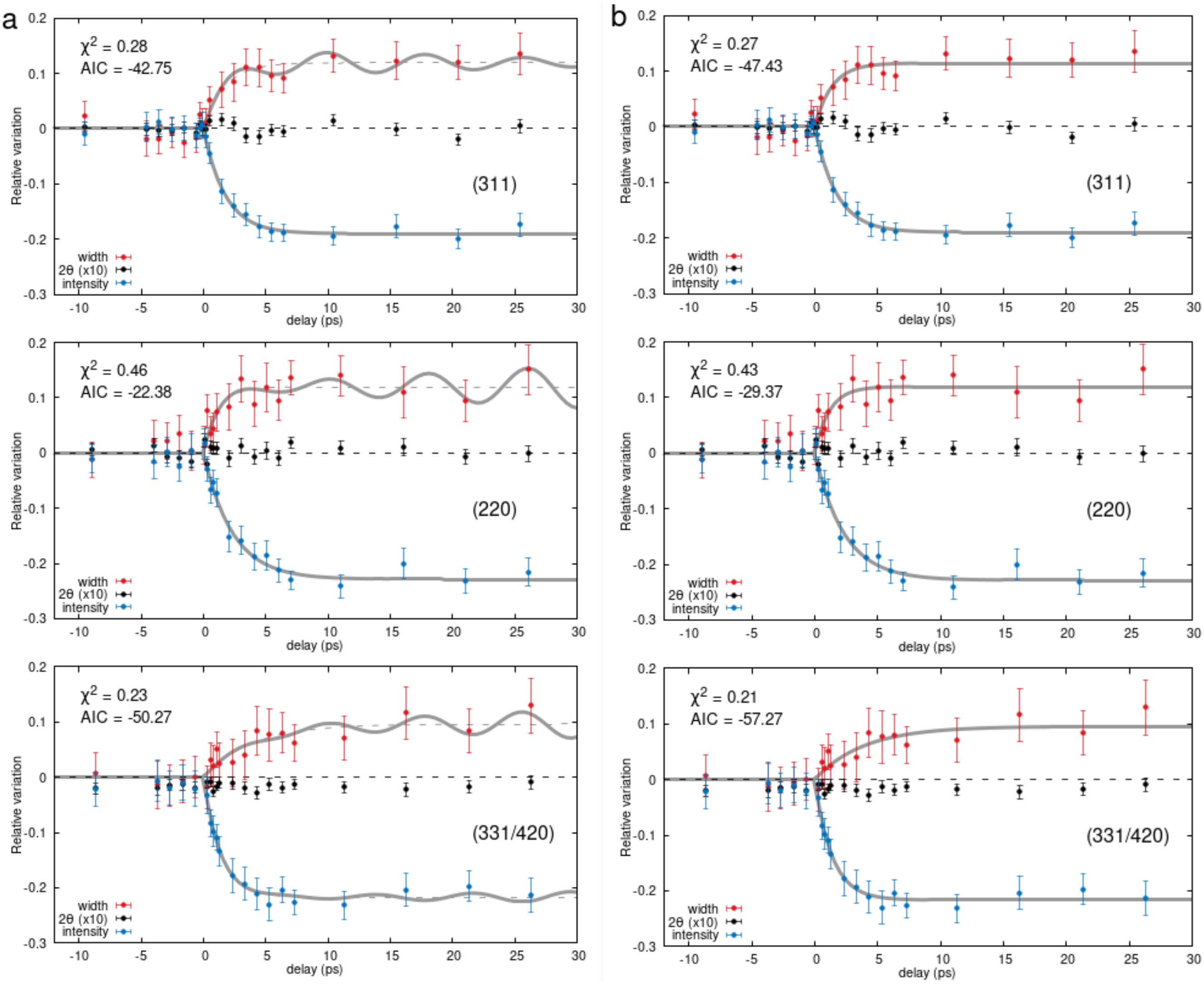


**Supplementary Figure 2. Fit of the dynamics of the (311), (220), and (331/420) Bragg peaks in pAu**. Gray lines are the fitting curves. Data points correspond to the relative variations of the extracted parameters: blue for peak intensity, red for peak width, and black for the scattering angle (peak radial position), the latter scaled for readability. (a) Best fit using the functions defined by Eqs. 2a-2h (model A). (b) Best fit using simple exponential functions defined by Eq. 2a-2b (model B). Best fit parameters are reported in Supplementary Table 3 and 4.

### ***1.2 Analysis of diffuse scattering of the liquid gold fraction***

The diffuse scattering associated with the presence of liquid gold in the excited sample volume appears in the UED pattern as a broad halo located in the scattering vector range of 2-3 $Å^{-1}$ (Mo *et al., Science* 1451, 360 *(*2018)), similar to the Debye-Scherrer rings generated by the polycrystalline gold (p-Au) sample (Supplementary Fig. 3a). In order to isolate this feature from the diffraction pattern of the monocrystalline gold (c-Au), which is dominated by intense Bragg peaks, the coherent reflections were masked prior to proceeding with the radial integration of the pattern (Supplementary Fig. 3b). The same masks were applied to both the pumped and unpumped diffraction patterns.

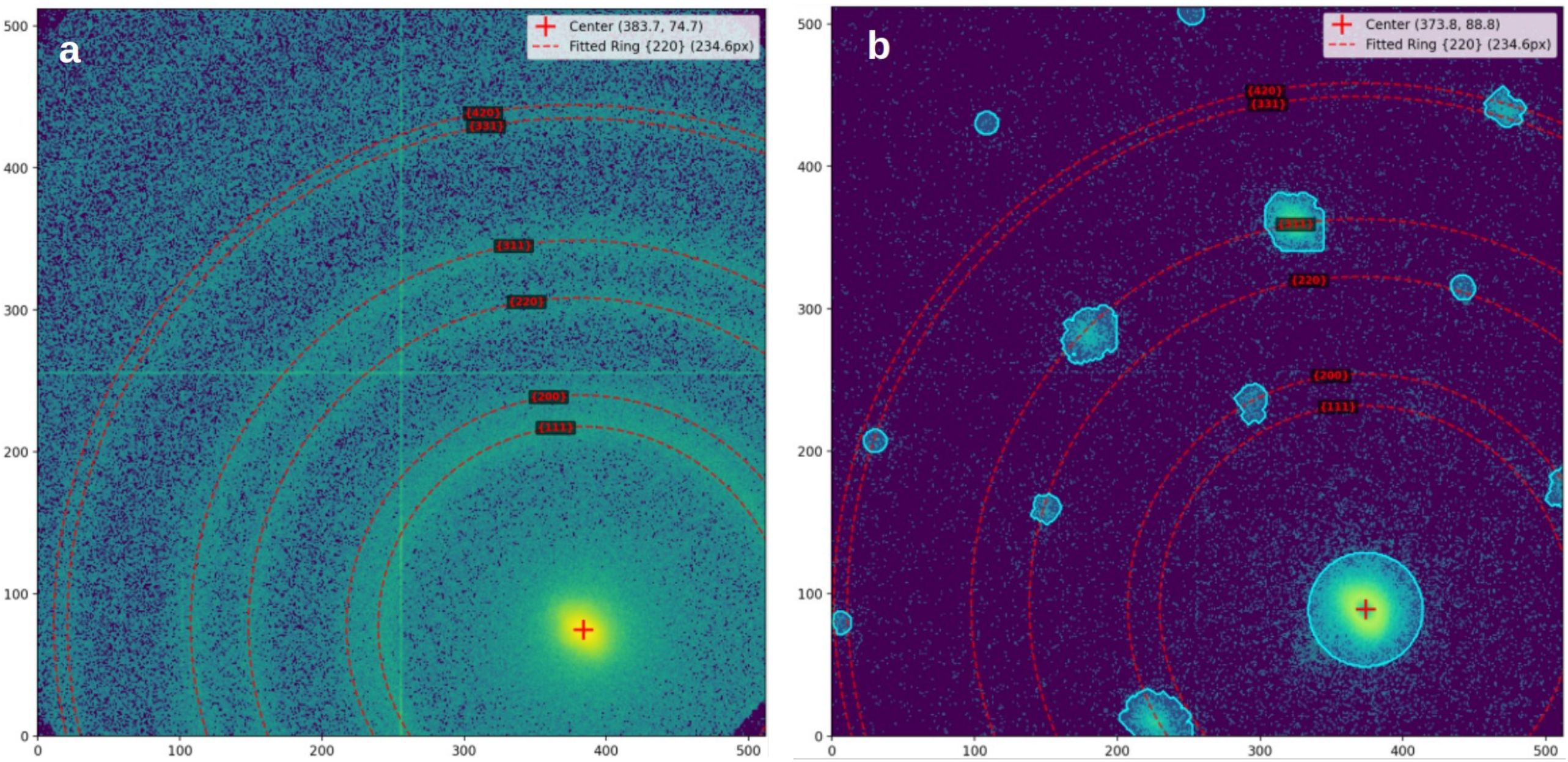


**Supplementary Figure 3. Analysis of the UED patterns to isolate the S(q) of liquid gold.** (a) The diffraction pattern of the unpumped p-Au sample is used as a reference to define the center of the diffraction pattern and to obtain the correct radial calibration between pixel position and scattering vector. (b) The calibration obtained with the p-Au pattern is applied to the c-Au pattern. The intense Bragg peaks present in the c-Au pattern are masked and excluded from the calculation of the radial intensity profiles.

After radial integration, the scattering profiles of the pumped and unpumped c-Au sample were plotted for every available pump-probe delay. The radial profiles of pumped and unpumped patterns at negative delays are coincident and their difference is zero within the experimental noise (Supplementary Fig. 4a,c). On the other hand, at positive delays, a peak emerges from the noise in the scattering vector region of 2-3 $Å^{-1}$ of the pumped pattern. This peak, fitted by a Gaussian curve (Supplementary Fig. 4b,d), appears only after exposure to the FEL pump and is compatible with the principal peak of the S(q) structure factor of the liquid gold phase. The normalized intensity of the S(q) peak, extracted from the area of the Gaussian fit, is reported as a function of the pump-probe delay in Fig 3i of the main text.

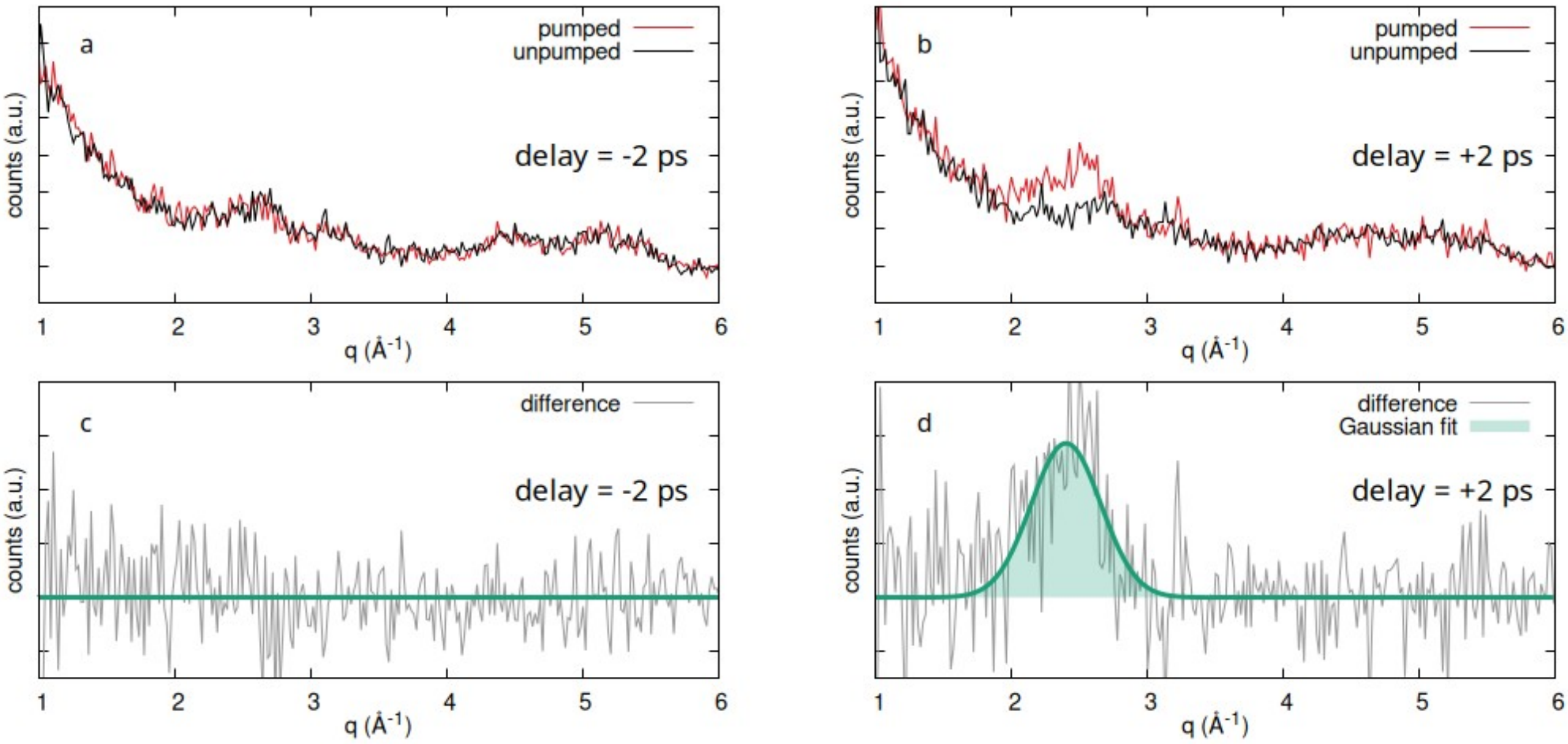


**Supplementary Figure 4. Appearance of the primary peak of the structure factor S(q) of liquid gold.** Radially integrated UED profiles for (a) a negative pump-probe delay (-2 ps) and (b) a positive delay (+2 ps) as a function of the scattering vector $q$. The difference between the pumped and unpumped profiles is reported for the same (c) negative and (d) positive delays. The peak emerging in the difference profile at positive delay (d) is assigned to the S(q) of liquid gold and is fitted by a Gaussian curve (green curve).

### *1.3 Determination of excitation region sizes in the sample*

The transverse profiles of the electron-probe and FEL-pump beams were characterized using YAG:Ce screen images recorded at the sample plane. Both beams exhibit Gaussian transverse distributions, with $\sigma_{FEL}$ = 34 um and $\sigma_e$ = 77 um (Supplementary Fig. 5). Under these conditions, the electron probe samples regions of the gold foil subjected to different excitation levels, depending on the radial distance from the center of the FEL pump. We distinguish three regimes (Fig. 1c): 1) fully melted sample, 2) solid-liquid coexistence, 3) solid sample region.

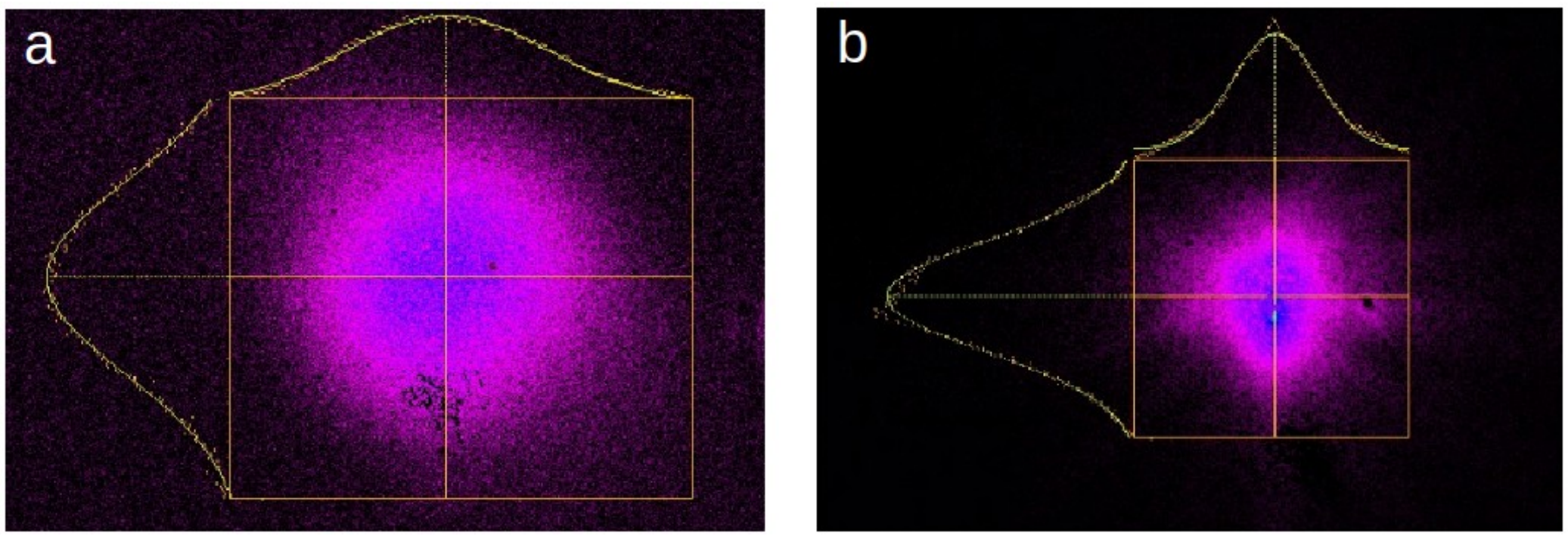


**Supplementary Figure 5. Imaging of the pump and probe beams on a YAG:Ce screen placed at the sample plane**. The beam profiles are fitted using Gaussian functions along the horizontal and vertical directions. a) electron beam spatial profile, $\sigma_e$ = 77 μm; b) FEL beam spatial profile, $\sigma_{FEL}$ = 34 μm.

We compare three different approaches to estimate the fractions of the electron probe beam that sample the three distinct excitation regimes of the gold foil.

1) <u>Semi-empirical approach.</u> Based on our simulations and on the results of Mo *et al.* (Ref. 11), we set the center of the solid–liquid coexistence regime at a pump energy density of 0.18 MJ/kg. Experiments (Ref. 11) report a complete-melting threshold of 0.25 MJ/kg, in good agreement with our simulations, which predict an almost completely molten foil at 0.27 MJ/kg. Using these values, we assign the range 0.09-0.27 MJ/kg as the domain of solid–liquid coexistence. For a sample thickness of 20 nm, this corresponds to a fluence (F) range of 3.4-10.4 $mJ/cm^2$. During the experiment the FEL pump delivered a total energy $E_{tot} \approx 28$ µJ to the sample. Using this information, we determine that the solid–liquid coexistence region lies within the annulus defined by $r_{max}$ - $r_{min}$ , with $r=\sigma \cdot sqrt(2ln(F_0/F(r)))$, where $F_0=E_{tot}/(2\pi\sigma_{FEL}^2)$. This yields radii $r_{min}$=91 μm and $r_{max}$=105 μm. The fraction of electrons probing this annulus is: $p=\exp(-r_{min}^2 / 2\sigma_e^2) - \exp(-r_{max}^2 / 2\sigma_e^2)$ which results in approximately 10%. About 51% of the electron bunch probes the fully melted region, while the remaining 39% probes the solid portion of the sample.

2) <u>2D-TTM simulations.</u> Dedicated simulations were performed to calculate the radial distributions of the electron ($T_e$) and lattice temperature ($T_l$) following excitation. The temperature fields $T_e(r,z,t)$ and $T_l(r,z,t)$ were computed using a two-dimensional two-temperature model (2D-TTM) in cylindrical coordinates on a 501×21 r-z grid ($L_r$=250 μm, $L_z$=20 nm) with an explicit time step dt=0.01fs, up to 150 ps. The initial conditions were set to $T_e = T_l = 300$ K. At each time step, the diffusion equations (Eqs. 3a and 3b) were solved using tabulated $C_e(T_e)$ and $G(T_e)$ (Ref. 53), together with an electron thermal conductivity $\kappa_e(T_e)$ (ref 54). Owing to the high electronic thermal conductivity of gold and the small film thickness (20 nm), the calculations show that $T_e$ rapidly becomes effectively homogeneous across the film thickness, while retaining a radial dependence. The laser heating term

was modeled as a Gaussian in both time and space using Eq. 7, rewritten in cylindrical coordinates. Zero-flux (Neumann) boundary conditions were applied, ensuring that no heat flux crosses the domain boundaries. In compact form: $\boldsymbol{n} \cdot \nabla T_e = 0$ and $\boldsymbol{n} \cdot \nabla T_l = 0$, where $\boldsymbol{n}$ is the outward unit vector normal to the boundary. In cylindrical coordinates this corresponds to $\delta T_{e,l}/\delta r = 0$ at $r = 0$ and $r = L_r$, $\delta T_{e,l}/\delta z = 0$ at $z = 0$ and $z = L_z$. The simulated radial lattice-temperature profiles were used to estimate the fraction of the electron probe sampling selected temperature windows. The radial domain was discretized into concentric rings classified according to the local lattice temperature: $T_l < 800$ K (region $w_1$, solid sample), $800$ K $\leq T_l \leq 1950$ K (region $w_2$, solid-liquid coexistence), $T_l > 1950$ K (region $w_3$, melted sample). Each ring was weighted by the normalized radial probability of the 2D Gaussian electron probe ($\sigma_e = 77$ µm). The probe fractions were obtained by summing the weighted contributions within each selected region ($w_1$, $w_2$, $w_3$), with $\Sigma_i\ w_i = 1$. The resulting temperature maps are shown in Supplementary Fig. 6. At 25 ps, we find that 53.2% of the electron bunch probes the fully melted region, 10.1% probes the solid-liquid coexistence region, the remaining 36.7% probes the solid portion of the sample.

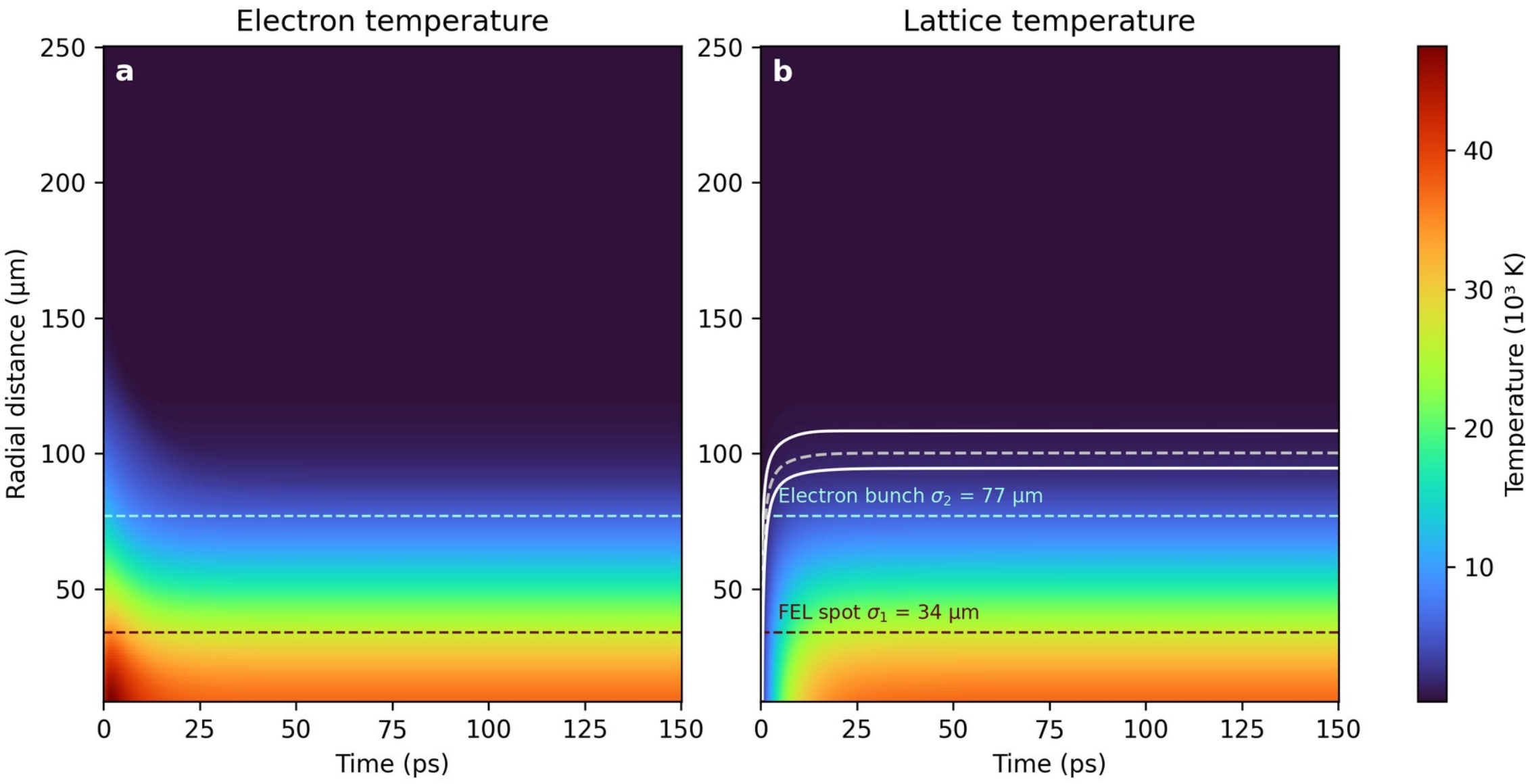


**Supplementary Figure 6. Radial and temporal evolution of electron and lattice temperatures following excitation**. Temperature maps calculated using a 2D two-temperature model (2D-TTM): (a) electron temperature; (b) lattice temperature. The solid–liquid coexistence regime is indicated by the region between the two white curves.

3) <u>UED intensity variation.</u> The final approach consists of combining the experimental and simulated time-dependent intensities of the $(\bar{3}1\bar{1})$ Bragg peak, focusing on the exponential baselines. The asymptotic limits of these baselines provide information on the relative fractions of the three excitation regimes. Supplementary Fig. 7a shows the experimental baseline ($\delta_{exp}$), the simulated baseline for the solid–liquid coexistence ($\delta_{S\text{-}L}$), and the hypothetical baseline for fully molten gold ($\delta_L$), the latter obtained using the same decay time as the experimental curve and fixing the asymptote at –1. The experimental baseline can be approximated as a linear combination: $\delta_{exp} = c_1\delta_L + c_2\delta_{S\text{-}L} + c_3\delta_S$, where the contribution from the unexcited solid region is negligible ($\delta_S \approx 0$). Setting $c_2 = 0.1$, consistent with the 2D-TTM calculation above, we find that about 35% of the probe

electrons originates from the fully melted region to reproduce the experimental dynamics (Supplementary Fig. 7b).

The results of the three approaches are summarized in Supplementary Table 5. By comparing the outcomes of the different methodologies, and taking into account experimental uncertainties as well as inherent differences between simulated and experimental conditions, we arrive at a plausible estimate that reflects the spread of the different approaches and the intrinsically blurred boundaries between adjacent regions. We estimate that 45±10% of the electrons probe the fully melted region, 10±5% probe the solid–liquid coexistence region, and 45±10% probe the fully solid portion of the sample.

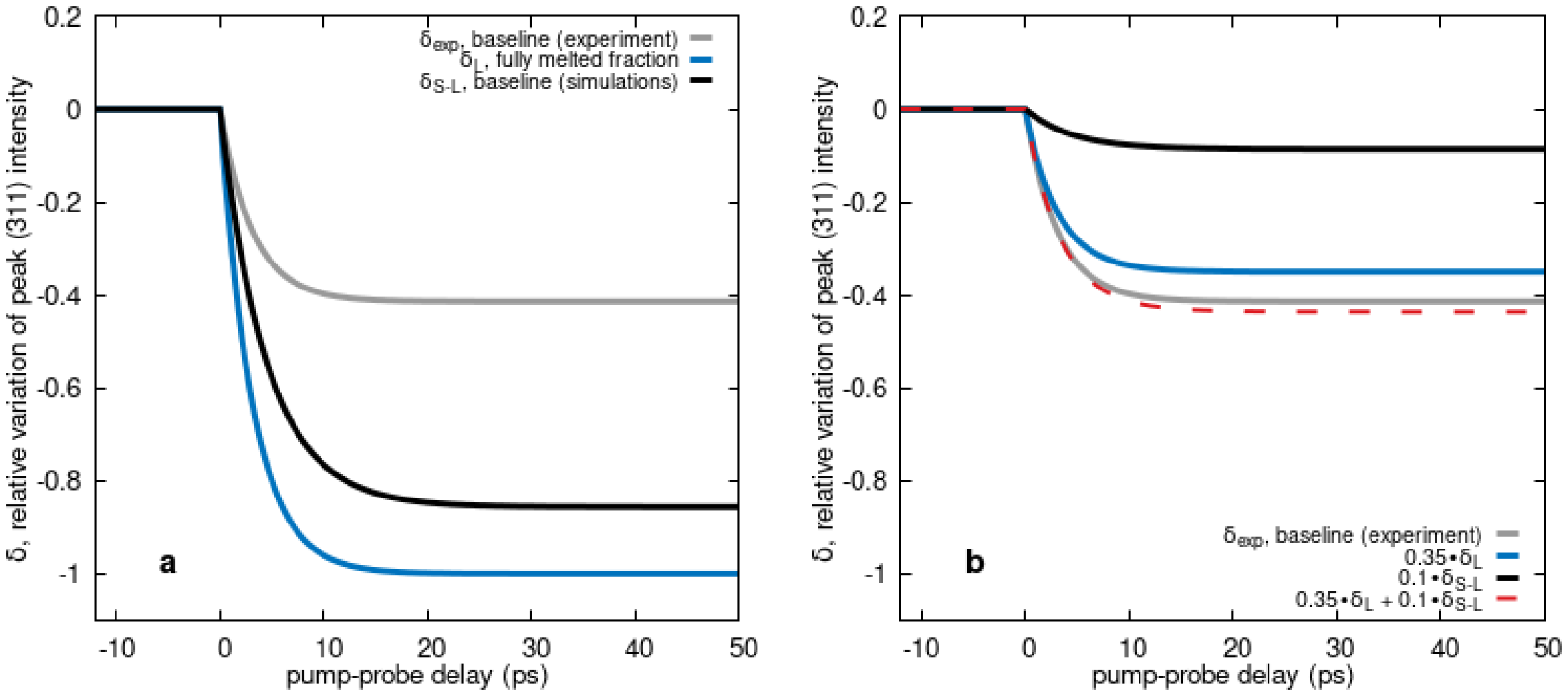


**Supplementary Figure 7. Assessment of the contributions of the different excitation regimes to the UED signal.** (a) Exponential-decay baselines of the $(\overline{3}1\overline{1})$ Bragg-peak intensity for the experimental data, the fully melted region, and the solid–liquid coexistence region. (b) Rescaled baselines for the fully melted and solid–liquid coexistence regions, combined to reproduce the experimental baseline.

| | Method 1:<br>semi-empirical approach | Method 2:<br>2D-TTM simulations | Method 3:<br>UED intensity variation | Final estimate |
| --- | --- | --- | --- | --- |
| Fully melted | *51%* | *53.2%* | *35%* | *45 ± 10%* |
| Coexistence region | *10%* | *10.1%* | *10%* | *10 ± 5%* |
| Fully solid | *39%* | *36.7%* | *55%* | *45 ± 10%* |

**Supplementary Table 5. Estimated fractions of probe electrons sampling the three different excitation regimes of the sample.** Three complementary approaches were employed to assess how the electron bunch is distributed across the sample.

## 2 Supplementary numerical calculations

### *2.1 Insights into the ultrafast dynamics of Bragg peak width*

Supplementary Fig. 8a shows the evolution of the c-Au sample thickness after excitation. The amplitude of the picosecond modulation is comparable in the solid–liquid coexistence regime (energy density: 0.18 MJ/kg) and in the fully warm solid regime (energy density: 0.12 MJ/kg), indicating that the periodic lattice strain driven by the breathing mode is similar in both cases. In contrast, Supplementary Fig. 8b reveals a markedly different behavior for the $(\bar{3}1\bar{1})$ Bragg peak width. The solid sample exhibits essentially no width modulation, whereas the solid-liquid coexistence regime shows a large and clearly resolved oscillation. This apparent discrepancy demonstrates that the mechanical lattice strain associated with the breathing mode is homogeneous and does not induce any appreciable periodic modulation of the peak width. The additional modulation observed exclusively in the coexistence regime must therefore originate from a distinct mechanism absent in the fully solid sample. Our simulations and analysis indicate that this mechanism is the periodic crystallization of transiently molten droplets, which cyclically alters the volume of nanocrystalline solid domains and, as dictated by the Scherrer equation, produces the observed modulation of the Bragg peak width.

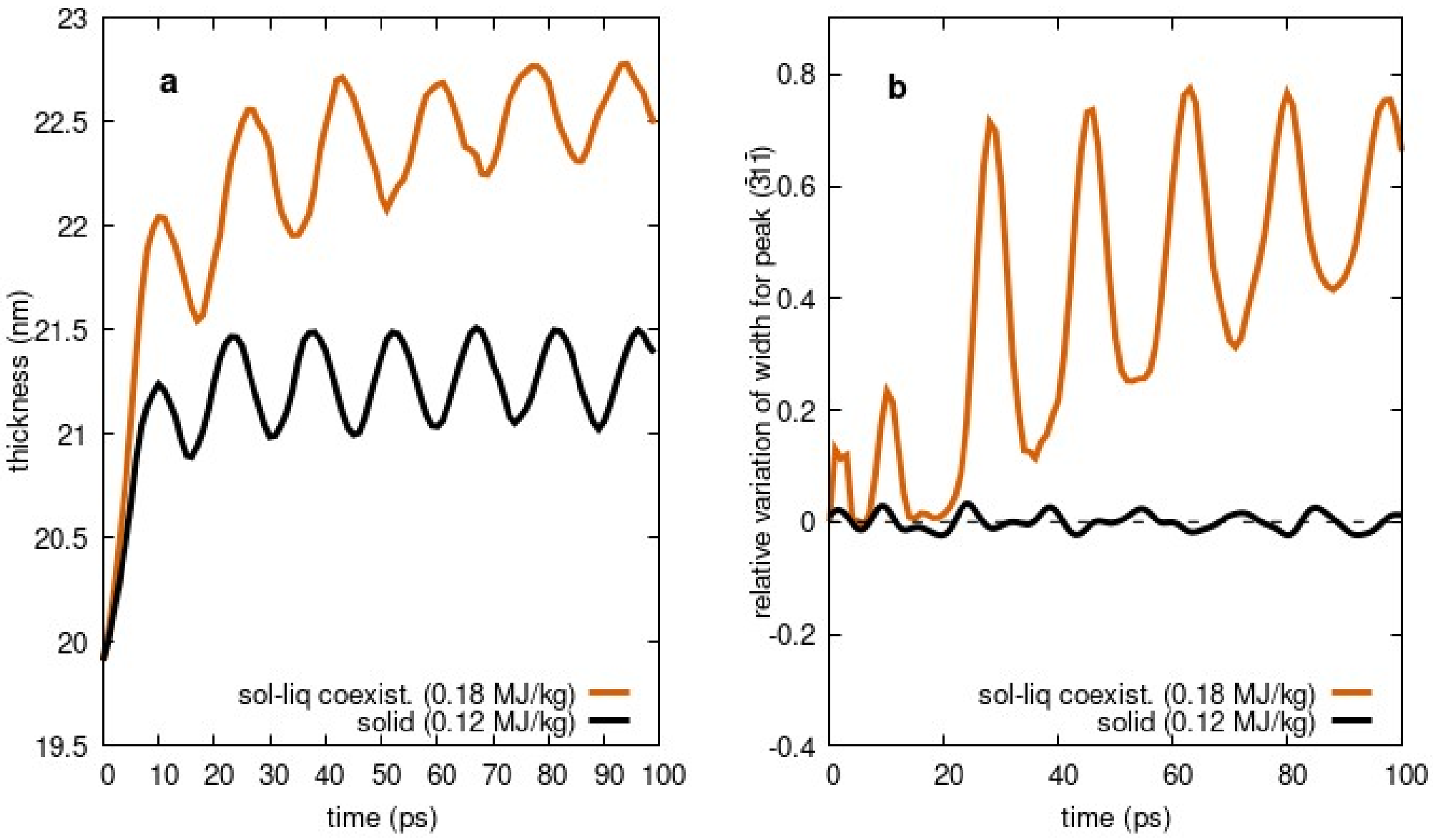


**Supplementary Figure 8**. **Insensitivity of the Bragg peak (311) width to lattice strain induced by the breathing mode**. Simulations are performed on a 20-nm-thick c-Au slab oriented along the ⟨001⟩ direction. (a) Time evolution of the sample thickness. (b) Corresponding dynamics of the (311) Bragg-peak width.

## *2.2 Effect of inhibiting the breathing mode on the lattice dynamics*

A dedicated calculation has been performed to assess the effect of artificially suppressing the breathing mode in a 15-nm-thick Au foil with $\langle 111 \rangle$ orientation. Supplementary Fig. 9 summarizes the results. The black curves show the normal evolution of the monitored quantities – pressure, temperature, sample thickness, and solid fraction – each exhibiting the same modulation period associated with the acoustic breathing mode.

The red curves illustrate the response of the same system when the pressure associated with the longitudinal acoustic standing wave is artificially set to zero at $t = 27$ ps. Once the breathing mode is suppressed, all quantities lose their periodic modulation. Notably, the solid fraction immediately stops oscillating and undergoes a gradual, monotonic decrease, with no indication of periodic recovery of crystalline order. These simulations therefore indicate that the presence of the acoustic breathing mode is required to sustain the observed cyclic increase of the solid fraction.

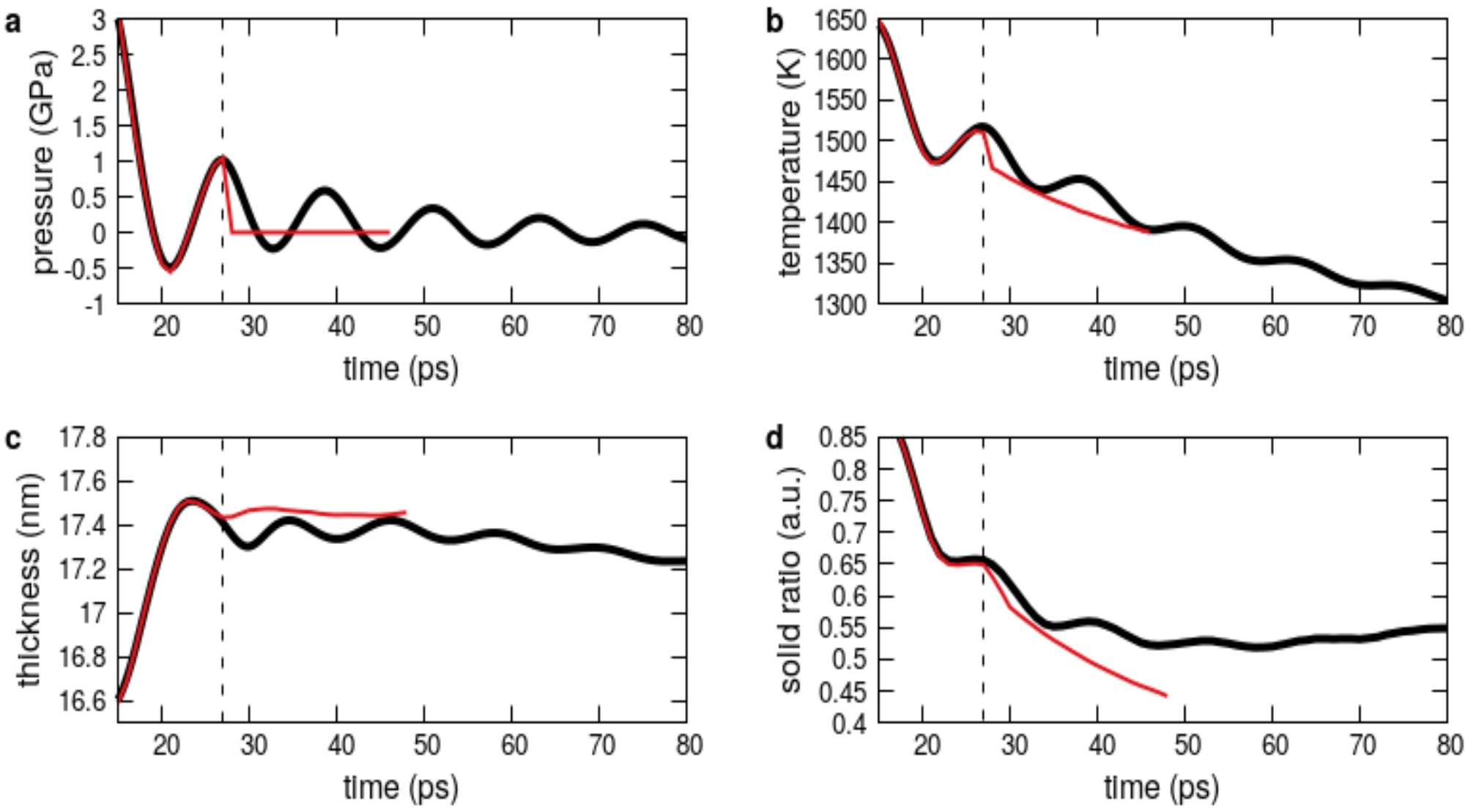


**Supplementary Figure 9**. **Effect of inhibiting the breathing mode.** Black curves show the calculated ultrafast dynamics of (a) pressure, (b) temperature, (c) thickness, and (d) solid fraction for a 15-nm-thick $\langle 111 \rangle$-oriented c-Au foil after excitation. Red curves show the corresponding dynamics when the pressure associated with the acoustic standing wave is artificially set to zero at $t = 27$ ps.

### ***2.3 Breathing mode for different crystal orientations***

Additional numerical calculations have been carried out to simulate the atomic dynamics of a gold mono-crystal of 20 nm thickness oriented in the direction ⟨111⟩. The dynamics of relevant parameters for both ⟨001⟩ and ⟨111⟩ orientations are shown in Supplementary Fig. 10. The laser driven stresses along the free direction of the sample (in this case, the ⟨111⟩ direction) generate high shear stresses on the slip plane of the FCC lattice (the (111) plane in the ⟨110⟩ direction). These stresses lower the effective barrier for Shockley-partial dislocation nucleation, thereby promoting the formation of stacking faults and twins. Under the simulated conditions, characterized by high lattice temperature and solid-liquid coexistence which reduce the shear modulus, this generates a higher dislocation density compared to the ⟨100⟩ orientation. This means that the breathing motion of thin Au films becomes more intense in specific crystal orientations. See references at the bottom of this section.

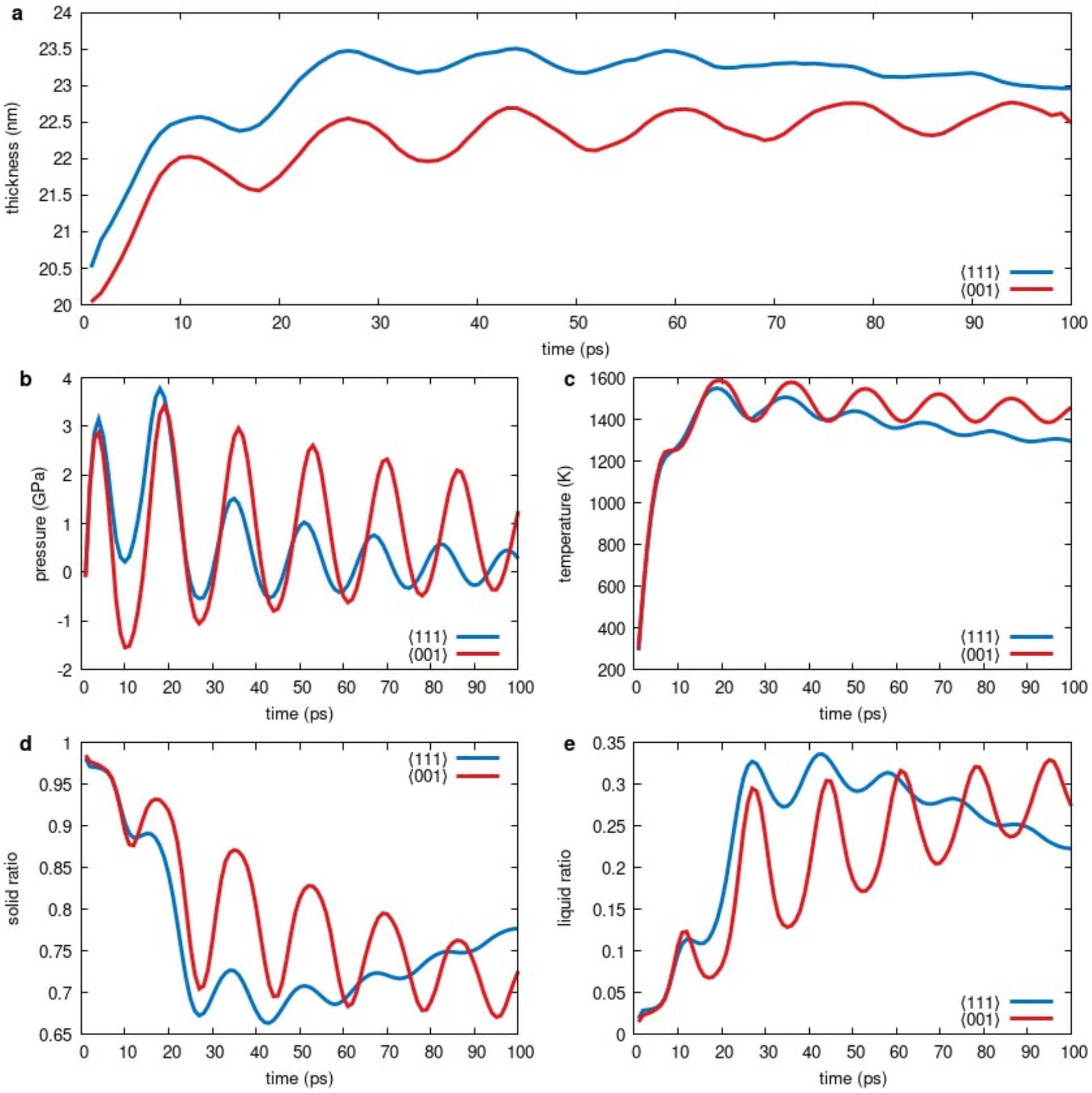


**Supplementary Figure 10**. **Effect of crystal orientation on the breathing motion**. Comparison of the relative variation of different simulated variables between the ⟨001⟩ and ⟨111⟩ orientations for a gold single-crystal sample excited to 0.18 MJ/kg. (a) sample thickness; (b) pressure; (c) temperature; (d) solid ratio; (e) liquid ratio.




\clearpage



\begin{thebibliography}{10}
	\expandafter\ifx\csname url\endcsname\relax
	\def\url#1{\burl{#1}}\fi
	\expandafter\ifx\csname urlprefix\endcsname\relax\def\urlprefix{URL }\fi
	\providecommand{\bibinfo}[2]{#2}
	\providecommand{\eprint}[2][]{\url{#2}}
	\providecommand{\doi}[1]{\url{https://doi.org/#1}}
	\bibcommenthead
	
	\bibitem{Bra1913}
	\bibinfo{author}{Bragg, W.}
	\newblock \bibinfo{title}{The reflection of x-rays by crystals [3]}.
	\newblock \emph{\bibinfo{journal}{Nature}} \textbf{\bibinfo{volume}{91}},
	\bibinfo{pages}{477} (\bibinfo{year}{1913}).
	
	\bibitem{ShuWol1948}
	\bibinfo{author}{Shull, C.~G.} \& \bibinfo{author}{Wollan, E.~O.}
	\newblock \bibinfo{title}{X-ray, electron, and neutron diffraction}.
	\newblock \emph{\bibinfo{journal}{Science}} \textbf{\bibinfo{volume}{108}},
	\bibinfo{pages}{69--75} (\bibinfo{year}{1948}).
	
	\bibitem{Cow1995}
	\bibinfo{author}{Cowley, J.~M.}
	\newblock \emph{\bibinfo{title}{Diffraction Physics}}
	(\bibinfo{publisher}{Elsevier Science}, \bibinfo{year}{1995}).
	
	\bibitem{KemAlc2017}
	\bibinfo{author}{Kemp, T.~J.} \& \bibinfo{author}{Alcock, N.~W.}
	\newblock \bibinfo{title}{100 years of x-ray crystallography}.
	\newblock \emph{\bibinfo{journal}{Science Progress}}
	\textbf{\bibinfo{volume}{100}}, \bibinfo{pages}{25--44}
	(\bibinfo{year}{2017}).
	
	\bibitem{WilMou1984}
	\bibinfo{author}{Williamson, S.}, \bibinfo{author}{Mourou, G.} \&
	\bibinfo{author}{Li, J. C.~M.}
	\newblock \bibinfo{title}{Time-resolved laser-induced phase transformation in
		aluminum}.
	\newblock \emph{\bibinfo{journal}{Phys. Rev. Lett.}}
	\textbf{\bibinfo{volume}{52}}, \bibinfo{pages}{2364--2367}
	(\bibinfo{year}{1984}).
	
	\bibitem{SidCav1999}
	\bibinfo{author}{Siders, C.~W.} \emph{et~al.}
	\newblock \bibinfo{title}{Detection of nonthermal melting by ultrafast x-ray
		diffraction}.
	\newblock \emph{\bibinfo{journal}{Science}} \textbf{\bibinfo{volume}{286}},
	\bibinfo{pages}{1340--1342} (\bibinfo{year}{1999}).
	
	\bibitem{RouRis2001}
	\bibinfo{author}{Rousse, A.} \emph{et~al.}
	\newblock \bibinfo{title}{Non-thermal melting in semiconductors measured at
		femtosecond resolution}.
	\newblock \emph{\bibinfo{journal}{Nature}} \textbf{\bibinfo{volume}{410}},
	\bibinfo{pages}{65--67} (\bibinfo{year}{2001}).
	
	\bibitem{SokBlo2003}
	\bibinfo{author}{Sokolowski-Tinten, K.} \emph{et~al.}
	\newblock \bibinfo{title}{Femtosecond x-ray measurement of coherent lattice
		vibrations near the lindemann stability limit}.
	\newblock \emph{\bibinfo{journal}{Nature}} \textbf{\bibinfo{volume}{422}},
	\bibinfo{pages}{287--289} (\bibinfo{year}{2003}).
	
	\bibitem{SiwDwy2003}
	\bibinfo{author}{Siwick, B.~J.}, \bibinfo{author}{Dwyer, J.~R.},
	\bibinfo{author}{Jordan, R.~E.} \& \bibinfo{author}{Miller, R. J.~D.}
	\newblock \bibinfo{title}{An atomic-level view of melting using femtosecond
		electron diffraction}.
	\newblock \emph{\bibinfo{journal}{Science}} \textbf{\bibinfo{volume}{302}},
	\bibinfo{pages}{1382--1385} (\bibinfo{year}{2003}).
	
	\bibitem{FriRei2007}
	\bibinfo{author}{Fritz, D.~M.} \emph{et~al.}
	\newblock \bibinfo{title}{Ultrafast bond softening in bismuth: Mapping a
		solid's interatomic potential with x-rays}.
	\newblock \emph{\bibinfo{journal}{Science}} \textbf{\bibinfo{volume}{315}},
	\bibinfo{pages}{633--636} (\bibinfo{year}{2007}).
	
	\bibitem{MoChe2018}
	\bibinfo{author}{Mo, M.~Z.} \emph{et~al.}
	\newblock \bibinfo{title}{Heterogeneous to homogeneous melting transition
		visualized with ultrafast electron diffraction}.
	\newblock \emph{\bibinfo{journal}{Science}} \textbf{\bibinfo{volume}{360}},
	\bibinfo{pages}{1451--1455} (\bibinfo{year}{2018}).
	
	\bibitem{HohWel2000}
	\bibinfo{author}{Hohlfeld, J.} \emph{et~al.}
	\newblock \bibinfo{title}{Electron and lattice dynamics following optical
		excitation of metals}.
	\newblock \emph{\bibinfo{journal}{Chem. Phys.}} \textbf{\bibinfo{volume}{251}},
	\bibinfo{pages}{237--258} (\bibinfo{year}{2000}).
	
	\bibitem{ErnHar2009}
	\bibinfo{author}{Ernstorfer, R.} \emph{et~al.}
	\newblock \bibinfo{title}{The formation of warm dense matter: Experimental
		evidence for electronic bond hardening in gold}.
	\newblock \emph{\bibinfo{journal}{Science}} \textbf{\bibinfo{volume}{323}},
	\bibinfo{pages}{1033--1037} (\bibinfo{year}{2009}).
	
	\bibitem{KelGre2010}
	\bibinfo{author}{Kelton, K.} \& \bibinfo{author}{Greer, A.~L.}
	\newblock \emph{\bibinfo{title}{Nucleation in Condensed Matter: Applications in
			Materials and Biology}}  (\bibinfo{publisher}{Elsevier},
	\bibinfo{year}{2010}).
	
	\bibitem{Lut2019}
	\bibinfo{author}{Lutsko, J.~F.}
	\newblock \bibinfo{title}{How crystals form: A theory of nucleation pathways}.
	\newblock \emph{\bibinfo{journal}{Science Advances}}
	\textbf{\bibinfo{volume}{5}}, \bibinfo{pages}{eaav7399}
	(\bibinfo{year}{2019}).
	
	\bibitem{GoeGon2023}
	\bibinfo{author}{G\"{o}ppert, A.-K.}, \bibinfo{author}{Gonz\'{a}lez-Rubio, G.},
	\bibinfo{author}{Schnitzlein, S.} \& \bibinfo{author}{C\"{o}lfen, H.}
	\newblock \bibinfo{title}{A nanoparticle-based model system for the study of
		heterogeneous nucleation phenomena}.
	\newblock \emph{\bibinfo{journal}{Langmuir}} \textbf{\bibinfo{volume}{39}},
	\bibinfo{pages}{3580--3588} (\bibinfo{year}{2023}).
	
	\bibitem{AueFre2001}
	\bibinfo{author}{Auer, S.} \& \bibinfo{author}{Frenkel, D.}
	\newblock \bibinfo{title}{Prediction of absolute crystal-nucleation rate in
		hard-sphere colloids}.
	\newblock \emph{\bibinfo{journal}{Nature}} \textbf{\bibinfo{volume}{409}},
	\bibinfo{pages}{1020--1023} (\bibinfo{year}{2001}).
	
	\bibitem{Gam2011}
	\bibinfo{author}{Gamaly, E.}
	\newblock \bibinfo{title}{The physics of ultra-short laser interaction with
		solids at non-relativistic intensities}.
	\newblock \emph{\bibinfo{journal}{Physics Reports}}
	\textbf{\bibinfo{volume}{508}}, \bibinfo{pages}{91--243}
	(\bibinfo{year}{2011}).
	
	\bibitem{OudJon2007}
	\bibinfo{author}{van Oudheusden, T.} \emph{et~al.}
	\newblock \bibinfo{title}{{Electron source concept for single-shot sub-100 fs
			electron diffraction in the 100 keV range}}.
	\newblock \emph{\bibinfo{journal}{Journal of Applied Physics}}
	\textbf{\bibinfo{volume}{102}}, \bibinfo{pages}{093501}
	(\bibinfo{year}{2007}).
	
	\bibitem{SeaDen1979}
	\bibinfo{author}{Seah, M.~P.} \& \bibinfo{author}{Dench, W.~A.}
	\newblock \bibinfo{title}{Quantitative electron spectroscopy of surfaces: A
		standard data base for electron inelastic mean free paths in solids}.
	\newblock \emph{\bibinfo{journal}{Surface and Interface Analysis}}
	\textbf{\bibinfo{volume}{1}}, \bibinfo{pages}{2--11} (\bibinfo{year}{1979}).
	
	\bibitem{DanBen2014}
	\bibinfo{author}{Danailov, M.~B.} \emph{et~al.}
	\newblock \bibinfo{title}{Towards jitter-free pump-probe measurements at seeded
		free electron laser facilities}.
	\newblock \emph{\bibinfo{journal}{Opt. Express}} \textbf{\bibinfo{volume}{22}},
	\bibinfo{pages}{12869--12879} (\bibinfo{year}{2014}).
	
	\bibitem{LeeMoo2003}
	\bibinfo{author}{Lee, R.~W.} \emph{et~al.}
	\newblock \bibinfo{title}{Finite temperature dense matter studies on
		next-generation light sources}.
	\newblock \emph{\bibinfo{journal}{J. Opt. Soc. Am. B}}
	\textbf{\bibinfo{volume}{20}}, \bibinfo{pages}{770--778}
	(\bibinfo{year}{2003}).
	
	\bibitem{NdiWeb2022}
	\bibinfo{author}{Ndione, P.~D.}, \bibinfo{author}{Weber, S.~T.},
	\bibinfo{author}{Gericke, D.~O.} \& \bibinfo{author}{Rethfeld, B.}
	\newblock \bibinfo{title}{Nonequilibrium band occupation and optical response
		of gold after ultrafast {XUV} excitation}.
	\newblock \emph{\bibinfo{journal}{Scientific Reports}}
	\textbf{\bibinfo{volume}{12}} (\bibinfo{year}{2022}).
	
	\bibitem{HenGul1993}
	\bibinfo{author}{Henke, B.~L.}, \bibinfo{author}{Gullikson, E.~M.} \&
	\bibinfo{author}{Davis, J.~C.}
	\newblock \bibinfo{title}{X-ray interactions: photoabsorption, scattering,
		transmission, and reflection at {E}=50-30000 ev, {Z}=1-92}.
	\newblock \emph{\bibinfo{journal}{Atom Data Nucl Data}}
	\textbf{\bibinfo{volume}{54}}, \bibinfo{pages}{181--342}
	(\bibinfo{year}{1993}).
	
	\bibitem{ThoGra1986}
	\bibinfo{author}{Thomsen, C.}, \bibinfo{author}{Grahn, H.~T.},
	\bibinfo{author}{Maris, H.~J.} \& \bibinfo{author}{Tauc, J.}
	\newblock \bibinfo{title}{Surface generation and detection of phonons by
		picosecond light pulses}.
	\newblock \emph{\bibinfo{journal}{Phys. Rev. B}} \textbf{\bibinfo{volume}{34}},
	\bibinfo{pages}{4129--4138} (\bibinfo{year}{1986}).
	
	\bibitem{DhaRog1994}
	\bibinfo{author}{Dhar, L.}, \bibinfo{author}{Rogers, J.~A.} \&
	\bibinfo{author}{Nelson, K.~A.}
	\newblock \bibinfo{title}{Time-resolved vibrational spectroscopy in the
		impulsive limit}.
	\newblock \emph{\bibinfo{journal}{Chemical Reviews}}
	\textbf{\bibinfo{volume}{94}}, \bibinfo{pages}{157--193}
	(\bibinfo{year}{1994}).
	
	\bibitem{MatLar2015}
	\bibinfo{author}{Matsuda, O.}, \bibinfo{author}{Larciprete, M.~C.},
	\bibinfo{author}{{Li Voti}, R.} \& \bibinfo{author}{Wright, O.~B.}
	\newblock \bibinfo{title}{Fundamentals of picosecond laser ultrasonics}.
	\newblock \emph{\bibinfo{journal}{Ultrasonics}} \textbf{\bibinfo{volume}{56}},
	\bibinfo{pages}{3--20} (\bibinfo{year}{2015}).
	
	\bibitem{ParNie2005}
	\bibinfo{author}{Park, H.}, \bibinfo{author}{Nie, S.}, \bibinfo{author}{Wang,
		X.}, \bibinfo{author}{Clinite, R.} \& \bibinfo{author}{Cao, J.}
	\newblock \bibinfo{title}{Optical control of coherent lattice motions probed by
		femtosecond electron diffraction}.
	\newblock \emph{\bibinfo{journal}{The Journal of Physical Chemistry B}}
	\textbf{\bibinfo{volume}{109}}, \bibinfo{pages}{13854--13856}
	(\bibinfo{year}{2005}).
	
	\bibitem{NieWan2006}
	\bibinfo{author}{Nie, S.}, \bibinfo{author}{Wang, X.}, \bibinfo{author}{Park,
		H.}, \bibinfo{author}{Clinite, R.} \& \bibinfo{author}{Cao, J.}
	\newblock \bibinfo{title}{Measurement of the electronic gr\"uneisen constant
		using femtosecond electron diffraction}.
	\newblock \emph{\bibinfo{journal}{Phys. Rev. Lett.}}
	\textbf{\bibinfo{volume}{96}}, \bibinfo{pages}{025901}
	(\bibinfo{year}{2006}).
	
	\bibitem{WanNie2008}
	\bibinfo{author}{Wang, X.} \emph{et~al.}
	\newblock \bibinfo{title}{{Electronic Gr\"{u}neisen parameter and thermal
			expansion in ferromagnetic transition metal}}.
	\newblock \emph{\bibinfo{journal}{Applied Physics Letters}}
	\textbf{\bibinfo{volume}{92}}, \bibinfo{pages}{121918}
	(\bibinfo{year}{2008}).
	
	\bibitem{NicShy2011}
	\bibinfo{author}{Nicoul, M.}, \bibinfo{author}{Shymanovich, U.},
	\bibinfo{author}{Tarasevitch, A.}, \bibinfo{author}{von~der Linde, D.} \&
	\bibinfo{author}{Sokolowski-Tinten, K.}
	\newblock \bibinfo{title}{{Picosecond acoustic response of a laser-heated
			gold-film studied with time-resolved x-ray diffraction}}.
	\newblock \emph{\bibinfo{journal}{Applied Physics Letters}}
	\textbf{\bibinfo{volume}{98}}, \bibinfo{pages}{191902}
	(\bibinfo{year}{2011}).
	
	\bibitem{BugEsm2011}
	\bibinfo{author}{Bugayev, A.}, \bibinfo{author}{Esmail, A.},
	\bibinfo{author}{Abdel-Fattah, M.} \& \bibinfo{author}{Elsayed-Ali, H.~E.}
	\newblock \bibinfo{title}{{Coherent phonons in bismuth film observed by
			ultrafast electron diffraction}}.
	\newblock \emph{\bibinfo{journal}{AIP Advances}} \textbf{\bibinfo{volume}{1}},
	\bibinfo{pages}{012117} (\bibinfo{year}{2011}).
	
	\bibitem{LiAsh2017}
	\bibinfo{author}{Li, R.}, \bibinfo{author}{Ashour, O.~A.},
	\bibinfo{author}{Chen, J.}, \bibinfo{author}{Elsayed-Ali, H.~E.} \&
	\bibinfo{author}{Rentzepis, P.~M.}
	\newblock \bibinfo{title}{{Femtosecond laser induced structural dynamics and
			melting of Cu (111) single crystal. An ultrafast time-resolved x-ray
			diffraction study}}.
	\newblock \emph{\bibinfo{journal}{Journal of Applied Physics}}
	\textbf{\bibinfo{volume}{121}}, \bibinfo{pages}{055102}
	(\bibinfo{year}{2017}).
	
	\bibitem{LiEls2019}
	\bibinfo{author}{Li, R.} \emph{et~al.}
	\newblock \bibinfo{title}{Ultrafast time-resolved structural changes of
		thin-film ferromagnetic metal heated with femtosecond optical pulses}.
	\newblock \emph{\bibinfo{journal}{Journal of Chemical Physics}}
	\textbf{\bibinfo{volume}{151}} (\bibinfo{year}{2019}).
	
	\bibitem{WuTan2022}
	\bibinfo{author}{Wu, J.} \emph{et~al.}
	\newblock \bibinfo{title}{Ultrafast atomic view of laser-induced melting and
		breathing motion of metallic liquid clusters with mev ultrafast electron
		diffraction}.
	\newblock \emph{\bibinfo{journal}{Proceedings of the National Academy of
			Sciences of the United States of America}} \textbf{\bibinfo{volume}{119}}
	(\bibinfo{year}{2022}).
	
	\bibitem{MusMoo2010}
	\bibinfo{author}{Musumeci, P.}, \bibinfo{author}{Moody, J.~T.},
	\bibinfo{author}{Scoby, C.~M.}, \bibinfo{author}{Gutierrez, M.~S.} \&
	\bibinfo{author}{Westfall, M.}
	\newblock \bibinfo{title}{{Laser-induced melting of a single crystal gold
			sample by time-resolved ultrafast relativistic electron diffraction}}.
	\newblock \emph{\bibinfo{journal}{Applied Physics Letters}}
	\textbf{\bibinfo{volume}{97}}, \bibinfo{pages}{063502}
	(\bibinfo{year}{2010}).
	
	\bibitem{IvaZhi2003}
	\bibinfo{author}{Ivanov, D.~S.} \& \bibinfo{author}{Zhigilei, L.~V.}
	\newblock \bibinfo{title}{Combined atomistic-continuum modeling of short-pulse
		laser melting and disintegration of metal films}.
	\newblock \emph{\bibinfo{journal}{Phys. Rev. B}} \textbf{\bibinfo{volume}{68}},
	\bibinfo{pages}{064114} (\bibinfo{year}{2003}).
	
	\bibitem{HolGib2011}
	\bibinfo{author}{Holzwarth, U.} \& \bibinfo{author}{Gibson, N.}
	\newblock \bibinfo{title}{The {S}cherrer equation versus the
		`{D}ebye-{S}cherrer equation'}.
	\newblock \emph{\bibinfo{journal}{Nature Nanotechnology}}
	\textbf{\bibinfo{volume}{6}}, \bibinfo{pages}{534} (\bibinfo{year}{2011}).
	
	\bibitem{You1975}
	\bibinfo{author}{Young, D.}
	\newblock \emph{\bibinfo{title}{Phase Diagrams of the Elements}}
	(\bibinfo{publisher}{University of California Press}, \bibinfo{year}{1975}).
	
	\bibitem{OudPas2010}
	\bibinfo{author}{van Oudheusden, T.} \emph{et~al.}
	\newblock \bibinfo{title}{Compression of subrelativistic space-charge-dominated
		electron bunches for single-shot femtosecond electron diffraction}.
	\newblock \emph{\bibinfo{journal}{Phys. Rev. Lett.}}
	\textbf{\bibinfo{volume}{105}}, \bibinfo{pages}{264801}
	(\bibinfo{year}{2010}).
	
	\bibitem{PasVug2016}
	\bibinfo{author}{Pasmans, P. L. E.~M.}, \bibinfo{author}{van Vugt, D.~C.},
	\bibinfo{author}{van Lieshout, J.~P.}, \bibinfo{author}{Brussaard, G. J.~H.}
	\& \bibinfo{author}{Luiten, O.~J.}
	\newblock \bibinfo{title}{Extreme regimes of femtosecond photoemission from a
		copper cathode in a dc electron gun}.
	\newblock \emph{\bibinfo{journal}{Phys. Rev. Accel. Beams}}
	\textbf{\bibinfo{volume}{19}}, \bibinfo{pages}{103403}
	(\bibinfo{year}{2016}).
	
	\bibitem{DrXWorks}
	\bibinfo{author}{{DrX Works}}.
	\newblock \urlprefix\url{https://drx.works}.
	\newblock \bibinfo{note}{Accessed: 16-Jan-2025}.
	
	\bibitem{Pasvan2013}
	\bibinfo{author}{Pasmans, P.}, \bibinfo{author}{{van den Ham}, G.},
	\bibinfo{author}{{Dal Conte}, S.}, \bibinfo{author}{{van der Geer}, S.} \&
	\bibinfo{author}{Luiten, O.}
	\newblock \bibinfo{title}{Microwave tm010 cavities as versatile 4d electron
		optical elements}.
	\newblock \emph{\bibinfo{journal}{Ultramicroscopy}}
	\textbf{\bibinfo{volume}{127}}, \bibinfo{pages}{19--24}
	(\bibinfo{year}{2013}).
	\newblock \bibinfo{note}{Frontiers of Electron Microscopy in Materials
		Science}.
	
	\bibitem{RaaFra2023}
	\bibinfo{author}{de~Raadt, T. C.~H.}, \bibinfo{author}{Franssen, J. G.~H.} \&
	\bibinfo{author}{Luiten, O.~J.}
	\newblock \bibinfo{title}{Subpicosecond ultracold electron source}.
	\newblock \emph{\bibinfo{journal}{Phys. Rev. Lett.}}
	\textbf{\bibinfo{volume}{130}}, \bibinfo{pages}{205001}
	(\bibinfo{year}{2023}).
	
	\bibitem{GPT}
	\bibinfo{author}{{General Particle Tracer code}}.
	\newblock \urlprefix\url{https://www.pulsar.nl/gpt}.
	\newblock \bibinfo{note}{Accessed: 16-Jan-2025}.
	
	\bibitem{CinCle2014}
	\bibinfo{author}{Cinquegrana, P.} \emph{et~al.}
	\newblock \bibinfo{title}{Optical beam transport to a remote location for low
		jitter pump-probe experiments with a free electron laser}.
	\newblock \emph{\bibinfo{journal}{Phys. Rev. ST Accel. Beams}}
	\textbf{\bibinfo{volume}{17}}, \bibinfo{pages}{040702}
	(\bibinfo{year}{2014}).
	
	\bibitem{ASI}
	\bibinfo{author}{{Amsterdam Scientific Instruments}}.
	\newblock \urlprefix\url{https://www.amscins.com}.
	\newblock \bibinfo{note}{Accessed: 16-Jan-2025}.
	
	\bibitem{ReiCra2011}
	\bibinfo{author}{Reid, J.} \emph{et~al.}
	\newblock \bibinfo{title}{Tools for electron diffraction pattern simulation for
		the powder diffraction file}.
	\newblock \emph{\bibinfo{journal}{Microscopy Today}}
	\textbf{\bibinfo{volume}{19}}, \bibinfo{pages}{32--7} (\bibinfo{year}{2011}).
	
	\bibitem{GatBla2019}
	\bibinfo{author}{Gates-Rector, S.} \& \bibinfo{author}{Blanton, T.}
	\newblock \bibinfo{title}{The powder diffraction file: a quality materials
		characterization database}.
	\newblock \emph{\bibinfo{journal}{Powder Diffraction}}
	\textbf{\bibinfo{volume}{34}}, \bibinfo{pages}{352--60}
	(\bibinfo{year}{2019}).
	
	\bibitem{RoeKoe2014}
	\bibinfo{author}{R\"osken, L.~M.} \emph{et~al.}
	\newblock \bibinfo{title}{Time-dependent growth of crystalline
		{A}u$^0$-nanoparticles in cyanobacteria as self-reproducing bioreactors:
		1.{A}nabaena sp.}
	\newblock \emph{\bibinfo{journal}{Journal of Nanoparticle Research}}
	\textbf{\bibinfo{volume}{16}} (\bibinfo{year}{2014}).
	
	\bibitem{AniKap1974b}
	\bibinfo{author}{Anisimov, S.}, \bibinfo{author}{Kapeliovich, B.},
	\bibinfo{author}{Perelman, T.} \emph{et~al.}
	\newblock \bibinfo{title}{Electron emission from metal surfaces exposed to
		ultrashort laser pulses}.
	\newblock \emph{\bibinfo{journal}{Zh. Eksp. Teor. Fiz}}
	\textbf{\bibinfo{volume}{66}}, \bibinfo{pages}{375--377}
	(\bibinfo{year}{1974}).
	
	\bibitem{AniRet1997}
	\bibinfo{author}{Anisimov, S.~I.} \& \bibinfo{author}{Rethfeld, B.}
	\newblock \bibinfo{editor}{Konov, V.~I.} \& \bibinfo{editor}{Libenson, M.~N.}
	(eds) \emph{\bibinfo{title}{{Theory of ultrashort laser pulse interaction
				with a metal}}}.
	\newblock (eds \bibinfo{editor}{Konov, V.~I.} \& \bibinfo{editor}{Libenson,
		M.~N.}) \emph{\bibinfo{booktitle}{Nonresonant Laser-Matter Interaction
			(NLMI-9)}}, Vol. \bibinfo{volume}{3093}, \bibinfo{pages}{192 -- 203}.
	\bibinfo{organization}{International Society for Optics and Photonics}
	(\bibinfo{publisher}{SPIE}, \bibinfo{year}{1997}).
	
	\bibitem{LinZhi2008}
	\bibinfo{author}{Lin, Z.}, \bibinfo{author}{Zhigilei, L.~V.} \&
	\bibinfo{author}{Celli, V.}
	\newblock \bibinfo{title}{Electron-phonon coupling and electron heat capacity
		of metals under conditions of strong electron-phonon nonequilibrium}.
	\newblock \emph{\bibinfo{journal}{Phys. Rev. B}} \textbf{\bibinfo{volume}{77}},
	\bibinfo{pages}{075133} (\bibinfo{year}{2008}).
	
	\bibitem{PetIno2015}
	\bibinfo{author}{Petrov, Y.~V.} \emph{et~al.}
	\newblock \bibinfo{title}{Thermal conductivity of condensed gold in states with
		the strongly excited electron subsystem}.
	\newblock \emph{\bibinfo{journal}{Journal of Physics: Conference Series}}
	\textbf{\bibinfo{volume}{653}}, \bibinfo{pages}{012087}
	(\bibinfo{year}{2015}).
	
	\bibitem{DesOfo2024}
	\bibinfo{author}{Descamps, A.} \emph{et~al.}
	\newblock \bibinfo{title}{Evidence for phonon hardening in laser-excited gold
		using x-ray diffraction at a hard x-ray free electron laser}.
	\newblock \emph{\bibinfo{journal}{Science Advances}}
	\textbf{\bibinfo{volume}{10}}, \bibinfo{pages}{eadh5272}
	(\bibinfo{year}{2024}).
	
	\bibitem{DarGir2013}
	\bibinfo{author}{Daraszewicz, S.~L.} \emph{et~al.}
	\newblock \bibinfo{title}{Structural dynamics of laser-irradiated gold
		nanofilms}.
	\newblock \emph{\bibinfo{journal}{Phys. Rev. B}} \textbf{\bibinfo{volume}{88}},
	\bibinfo{pages}{184101} (\bibinfo{year}{2013}).
	
	\bibitem{BauGar2024}
	\bibinfo{author}{Bauerhenne, B.} \& \bibinfo{author}{Garcia, M.~E.}
	\newblock \bibinfo{title}{Unified description of thermal and nonthermal
		laser-induced ultrafast structural changes in materials}.
	\newblock \emph{\bibinfo{journal}{Scientific Reports}}
	\textbf{\bibinfo{volume}{14}}, \bibinfo{pages}{32168} (\bibinfo{year}{2024}).
	
	\bibitem{Lip2016}
	\bibinfo{author}{Lipp, V.}
	\newblock \emph{\bibinfo{title}{Atomistic-continuum modeling of ultrafast
			laser-induced melting of silicon targets}}.
	\newblock Ph.D. thesis, \bibinfo{school}{Kassel, Universit\"at Kassel,
		Fachbereich Mathematik und Naturwissenschaften, Institut f\"ur Physik}
	(\bibinfo{year}{2016}).
	
	\bibitem{HolMor1991}
	\bibinfo{author}{Holender, J.} \& \bibinfo{author}{Morgan, G.}
	\newblock \bibinfo{title}{Molecular dynamics simulations of a large structure
		of amorphous si and direct calculations of the structure factor}.
	\newblock \emph{\bibinfo{journal}{Journal of Physics: Condensed Matter}}
	\textbf{\bibinfo{volume}{3}}, \bibinfo{pages}{1947} (\bibinfo{year}{1991}).
	
\end{thebibliography}
\end{document}